\documentclass{aa}

\usepackage[varg]{txfonts}
\usepackage{graphicx}
\usepackage{amsmath}
\usepackage{float}
\usepackage{placeins}
\usepackage{stfloats}
\usepackage{natbib,twoopt}
\usepackage[dvipsnames]{xcolor}
\usepackage[breaklinks, colorlinks, citecolor=blue]{hyperref} 

\bibpunct{(}{)}{;}{a}{}{,} 
\makeatletter
\newcommandtwoopt{\citeads}[3][][]{\href{http://adsabs.harvard.edu/abs/#3}%
{\def\hyper@linkstart##1##2{}
\let\hyper@linkend\@empty\citealp[#1][#2]{#3}}}
\newcommandtwoopt{\citepads}[3][][]{\href{http://adsabs.harvard.edu/abs/#3}%
{\def\hyper@linkstart##1##2{}%
\let\hyper@linkend\@empty\citep[#1][#2]{#3}}}
\newcommandtwoopt{\citetads}[3][][]{\href{http://adsabs.harvard.edu/abs/#3}%
{\def\hyper@linkstart##1##2{}%
\let\hyper@linkend\@empty\citet[#1][#2]{#3}}}
\newcommandtwoopt{\citeyearads}[3][][]%
{\href{http://adsabs.harvard.edu/abs/#3}
{\def\hyper@linkstart##1##2{}%
\let\hyper@linkend\@empty\citeyear[#1][#2]{#3}}}
\makeatother
\newcommand{\ltan}{\lambda_{\mathrm{tan}}}
\newcommand{\lgrad}{\lambda_{\mathrm{grad}}}
\newcommand{\etan}{\boldsymbol{e}_{\mathrm{tan}}}
\newcommand{\egrad}{\boldsymbol{e}_{\mathrm{grad}}}

\begin{document}

\title{Radio depolarization canals induced by interferometric filtering as fingerprints of resolved-out magnetized structures}

\titlerunning{Radio depolarization canals induced by interferometric filtering as fingerprints of resolved-out magnetized structures}
\authorrunning{Berat et al.}

\author{Jack Berat\inst{1}
    \and Andrea Bracco\inst{2,3,4}
    \and Marc-Antoine Miville-Desch\^enes\inst{3}
    \and Patrick Hennebelle\inst{1}}

\institute{
    AIM, CEA, CNRS, Universit\'e Paris-Saclay, Universit\'e Paris Cit\'e, 91191 Gif-sur-Yvette, France
    \and
    LUX, Observatoire de Paris, Université PSL, Sorbonne Université, CNRS, 75014 Paris, France 
    \and 
    Laboratoire de Physique de l'ENS, Universit\'e Paris Cit\'e, \'Ecole normale sup\'erieure, Universit\'e PSL, Sorbonne Universit\'e, Observatoire de Paris, CNRS, 75005 Paris, France
    \and
    INAF Osservatorio Astrofisico di Arcetri, Largo Enrico Fermi, 5, 50125, Florence, Italy
}

\abstract{
Depolarization canals are elongated minima in diffuse Galactic polarized synchrotron emission, observed from the earliest polarization surveys to recent low-frequency interferometric observations with the Low Frequency Array (LOFAR). Besides beam depolarization, radio interferometers remove large-scale polarized emission because of their incomplete sampling of short baselines, potentially altering the observed morphology of depolarization canals.
}
{
We investigate how interferometric spatial filtering modifies the morphology of diffuse polarized synchrotron emission and the resulting depolarization canals, and whether the filtered structures still retain information about the underlying magnetic-field geometry.
}
{
We generated idealized synthetic synchrotron polarization maps in the 120–167 MHz range from a magnetohydrodynamic simulation that includes differential Faraday rotation without accounting for noise. A line of sight perpendicular to the mean magnetic field was selected to preserve a preferred projected field orientation. Faraday tomography and controlled Fourier-space filtering were used to emulate interferometric observations. We analyzed the spatial power spectra of the polarized emission together with the morphology and orientation of depolarization canals.
}
{
Spatial filtering removes large-scale Stokes modes and shifts the apparent power of the nonlinear polarized-intensity observable toward smaller spatial scales, and fragments broad depolarized regions into a denser network of narrow depolarization canals. The filtered polarized morphology remains preferentially aligned with the projected magnetic field, with median $|\Delta\theta|$ ranging from $6.63^\circ$ to $8.37^\circ$, showing that spatial filtering preserves the large-scale magnetic anisotropy imprinted on the polarized emission. At the same time, the characteristic peak in the polarized-intensity power spectrum shifts with the filtering strength, showing that it is not a direct tracer of a unique physical scale.
}
{
Interferometric spatial filtering alone can produce narrow depolarization canals from broader depolarized regions while preserving information on the underlying magnetic-field geometry. Depolarization canals observed with interferometers, such as LOFAR, should therefore be interpreted as the combined result of the magnetized interstellar medium and the instrumental transfer function rather than as direct tracers of intrinsically narrow structures. They represent fingerprints of resolved-out magnetized structures. Although we demonstrate this for meter-wavelength synchrotron polarization, the same mechanism may affect interferometric polarimetric observations at centimeter-to-millimeter wavelengths.
}

\keywords{ISM: magnetic fields -- ISM: clouds -- polarization -- local interstellar matter -- radio continuum: ISM}
\maketitle
\nolinenumbers
\section{Introduction}
\label{Sec : Introduction}

Polarized radio emission is one of the primary tracers of cosmic magnetism. Synchrotron-emitting relativistic electrons produce linearly polarized radiation \citep{Ginzburg1965}, and as this radiation propagates through magnetized ionized gas, its polarization angle is rotated by Faraday rotation. Radio polarimetry therefore probes both the emitting plasma and the intervening magneto-ionic medium, providing access to magnetic-field geometry, thermal-electron structure, and interstellar turbulence \citep[e.g.,][]{Ferriere2021}.

Faraday rotation and magnetic-field tangling along the line of sight (LOS) produce depolarization, giving rise to characteristic structures in diffuse polarized emission. Among the most striking are depolarization canals: narrow, elongated minima that are typically one beam wide. They were first identified in Westerbork Synthesis Radio Telescope observations by \citet{Haverkorn2003,Haverkorn2004}, who established them as a widespread morphological feature of the diffuse polarized sky rather than an isolated peculiarity of individual fields. These authors interpreted the canals primarily as propagation effects rather than intrinsic filaments of synchrotron emission. Two physical mechanisms have since been distinguished \citep{Sokoloff1998, Fletcher2006, Fletcher2007}. In the first, canals result from beam depolarization in a foreground Faraday screen. Where the rotation measure (RM) changes abruptly across the beam, adjacent LOS acquire polarization angles differing by approximately $90^\circ$, and their polarized signals cancel within the telescope beam \citep{Haverkorn2004, Fletcher2006, Fletcher2007}. Such Faraday-depth discontinuities may arise at shocks in the magnetized interstellar medium (ISM), where compression can produce abrupt variations in the thermal-electron density and magnetic-field strength. In the second, canals arise from differential Faraday rotation within a layer that both emits and rotates. The polarized intensity vanishes along LOS where the Faraday depth of the layer satisfies $2\,|\mathrm{RM}|\,\lambda^2 = n\pi$, so the canals trace level lines of a smooth RM distribution rather than physical boundaries in the medium \citep{Shukurov2003}. The two classes have distinct observational discriminants. Canals produced by differential Faraday rotation are contours of RM and move across the sky as the wavelength changes, whereas screen canals remain tied to the RM discontinuities. Moreover, since level lines of a smooth scalar field generically do not cross, intersecting canals are expected for the screen mechanism but not for differential Faraday rotation \citep{Fletcher2006, Fletcher2007}. Similar structures have subsequently been reported in a variety of low-frequency polarimetric studies \citep[e.g.,][]{Gaensler2011, Iacobelli2013, West2022}.

While these studies established depolarization canals as a common feature of Galactic polarization, modern low-frequency interferometers have revealed a richer, more complex morphology. Thanks to the high angular resolution and sensitivity of the LOw Frequency ARray \citep[LOFAR;][]{VanHaarlem2013}, observations between 100 and 200 MHz have uncovered a highly filamentary polarized sky, where narrow, coherent depolarization canals can be traced over large areas and directly compared with independent tracers of the local magnetized ISM \citep{Jelic2015,Jelic2018,Turic2021,Erceg2022,Erceg2024a,Erceg2024b}. Analyses based on the LOFAR Two-meter Sky Survey \citep[LoTSS;][]{Shimwell2022} have shown that groups of depolarization canals exhibit preferred orientations relative to the plane-of-sky magnetic field inferred from starlight polarization and thermal dust emission, and that they are partly associated with nearby magnetized structures, particularly the surface of the Local Bubble \citep{Turic2021,Erceg2022,Erceg2024a,Erceg2024b}.

However, interferometric observations do not recover the complete polarized sky. Missing short baselines remove large-scale Fourier components from the reconstructed images, modifying both the amplitude and morphology of diffuse polarized emission. Consequently, it remains unclear to what extent the thin, high-contrast depolarization canals observed with LOFAR reflect intrinsically narrow structures in the magnetized ISM or instead result from the interferometric transfer function acting on broader polarized structures.

In this paper, we investigate this question using synthetic synchrotron polarization maps derived from magnetohydrodynamic (MHD) simulations. We employ the synthetic observations presented by \citet{Berat2026}, produced with the \texttt{MOOSE} post-processing code\footnote{\href{https://github.com/J-Berat/MOOSE}{https://github.com/J-Berat/MOOSE}}. By applying controlled Fourier-space filtering to the simulated polarization maps, we isolate the impact of interferometric spatial filtering on the observable polarized emission. Our analysis focuses on how filtering modifies the spatial distribution of polarized intensity, the morphology of depolarized regions and depolarization canals, their orientation relative to the projected magnetic field, and their connection with the underlying magnetic-field structure.

The paper is organized as follows. Section~\ref{Sec: Methods} describes the numerical simulations and analysis methodology. Section~\ref{Sec: Results} presents the effects of interferometric filtering on the polarized observables and depolarization canals. Section~\ref{Sec: Discussion} discusses the physical implications and limitations of our analysis, while Sect.~\ref{Sec: Conclusion} summarizes the main conclusions. The paper contains four appendices (\ref{Sec: Appendix Robustness to canal-extraction parameters} -- \ref{Sec: Appendix_power_transfer}) that provide analytical derivations, methodological details, and validation tests supporting the main results. 

\begin{figure*}[!t]
\centering
\resizebox{1\hsize}{!}
{\includegraphics{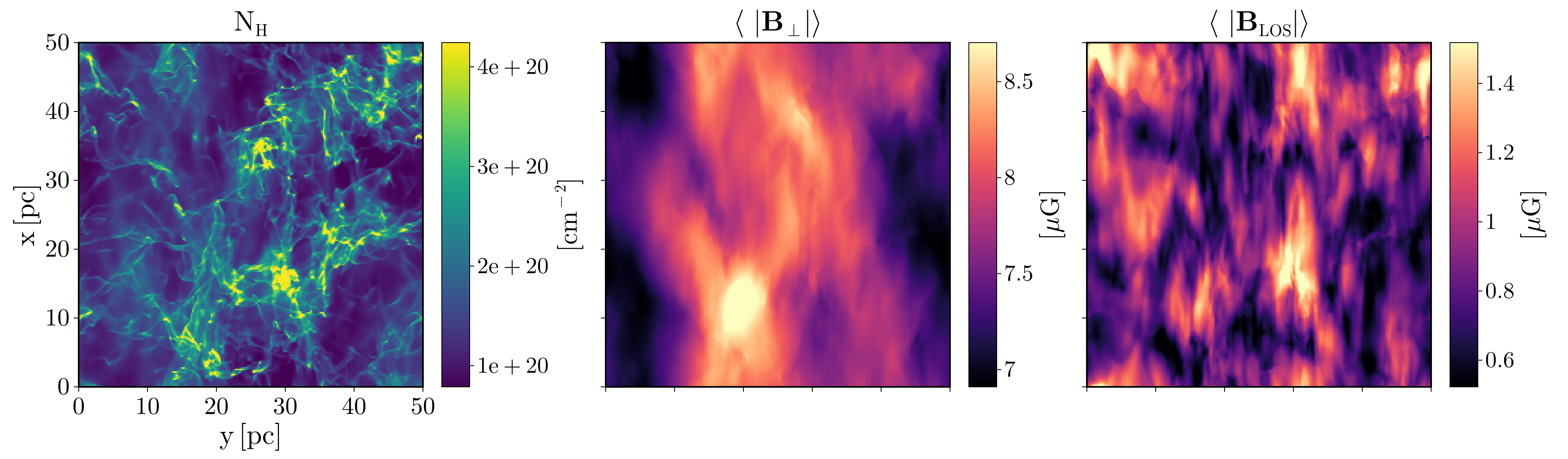}}
\caption{
\textit{Left:} Gas column density $N_{\rm H}$, \textit{middle:} LOS-averaged plane-of-sky
magnetic-field amplitude $\langle|B_\perp|\rangle$, and
\textit{right:} LOS magnetic-field amplitude $\langle|B_{\parallel}|\rangle$.
}
\label{fig:density_bperp_maps}
\end{figure*}

\section{Methods}
\label{Sec: Methods}

This section describes the numerical simulations, the construction of the synthetic Faraday-tomography data, the instrumental filtering, and the methodology used to identify and characterize depolarization canals. This study does not aim to reproduce a specific observation, baseline distribution, or imaging setup. We acknowledge that real data include noise and real imaging procedures, but we aim to isolate the filtering effect.

\subsection{Numerical simulations}
\label{Sec: Description_NumSim}

The synthetic data were produced from ideal MHD simulations performed with the \texttt{RAMSES} code \citep{Teyssier2002, Fromang2006}, using adaptive mesh refinement up to $1024^3$ \citep{Rashidi2024}. We used one realization from the simulation suite presented by \citet{Berat2026}, sampled on a Cartesian grid of $256^3$ pixels. The computational domain has a physical size of $L = 50$ pc, corresponding to a spatial resolution of $\Delta x \approx 0.2$ pc. The selected cube has a mean gas volume density $\langle n\rangle = 1.0$ cm$^{-3}$ and a mean magnetic-field strength $\langle |B| \rangle = 7.8~\mu$G.

The adopted physical conditions are representative of diffuse atomic clouds and atomic-to-molecular transition layers in the local ISM, similar to those probed in intermediate- and high-Galactic-latitude LoTSS fields. In this regime ($n_{\rm H}\sim 0.1$--$100~{\rm cm}^{-3}$; \citealt{Ferriere2001}), self-gravity is subdominant compared with turbulent and magnetic stresses and is therefore neglected. The cooling function follows \citet{Audit2005} and \citet{Wolfire2003}, including photoelectric heating on dust grains and cooling through electron recombination on dust and collisional excitation of Ly$\alpha$, C\,{\sc ii}, and O\,{\sc i}.

Turbulence was maintained through an Ornstein--Uhlenbeck forcing process in Fourier space \citep{Eswaran1988,Saury2014}. The forcing was injected at large scales ($1<k<3$), peaked at $k=2$, and was controlled by its amplitude and by the compressive-to-solenoidal weight.

Since the simulation does not explicitly compute the cosmic-ray electron (CRe) density, we prescribed it in post-processing, considering it spatially constant and uniform in the simulated box. For the CRe energy spectrum, we used the same power-law definition as in \citet{Padovani2018}.

\begin{table}[ht]
\centering
\caption{Physical and turbulent parameters of the tested simulation.}
\label{tab:simulation7_parameters}
\begin{tabular}{lc}
\hline
Parameter & Value \\
\hline
Sonic Mach number, $\mathcal{M}_{\rm s}$ & 1.39 \\
Alfv\'en Mach number, $\mathcal{M}_{\rm A}$ & 0.41 \\
Plasma beta, $\beta$ & 0.13 \\
Turbulent-to-mean field ratio, $\delta B_{\rm rms}/|\langle\vec{B}\rangle|$ & 0.23 \\
Compressive-to-solenoidal weight, $w_{\rm comp}/w_{\rm sol}$ & 1.0 \\
\hline
\end{tabular}
\end{table}

Throughout this work, we consider the configuration LOS $\perp \langle \vec{B} \rangle$ (Fig.~\ref{fig:density_bperp_maps}). In this geometry, the ordered mean field projects almost entirely onto the plane of the sky, so that $\langle\vec{B}_\perp\rangle \simeq \langle\vec{B}\rangle$, and the projected field retains a single preferred orientation. This configuration is similar to the ordered-field geometry inferred for the LOFAR 3C196 field by \citet{Jelic2015}, where depolarization canals are particularly prominent. The results presented below therefore apply to this specific ordered-field configuration rather than to an arbitrary LOS through the simulation suite.

\subsection{Faraday tomography}
\label{Sec: Faraday tomography}

Synthetic synchrotron observations were generated in a LOFAR-like setup using the same frequency range adopted in the LoTSS analysis of \citet{Erceg2022}, namely 120--167 MHz, with a frequency resolution of $\Delta\nu=0.098$ MHz. For the selected simulation and LOS $\perp \langle \vec{B} \rangle$, this yielded Stokes cubes $Q(x,y,\nu)$ and $U(x,y,\nu)$ over 480 frequency channels. The polarized intensity in each channel is
\begin{equation}
P_\nu(x,y) = \sqrt{Q_\nu(x,y)^2 + U_\nu(x,y)^2}.
\end{equation}

Faraday tomography was then performed following \citet{Burn1966} and \citet{Brentjens2005}. With $\lambda^2 = (c/\nu)^2$, the complex Faraday spectrum is
\begin{equation}
F(x,y,\phi) = \frac{1}{N_\lambda}\sum_{\ell=1}^{N_\lambda}
\left[Q_\ell(x,y) + i\,U_\ell(x,y)\right]
\exp\left[-2i\phi\left(\lambda_\ell^2-\lambda_0^2\right)\right],
\end{equation}

where $\lambda_0^2$ is the mean sampled $\lambda^2$, and $\phi$ is the Faraday depth, which measures the cumulative Faraday rotation along the LOS due to the thermal electron density, $n_e$, and the LOS magnetic-field component, $B_{\parallel}$. On the simulation grid, it was evaluated as

\begin{equation}
\phi_j(x,y)=0.81\,\Delta s \sum_{m=1}^{j} n_e(x,y,m)\,B_{\parallel}(x,y,m),
\end{equation}

where $\phi$ is expressed in rad m$^{-2}$, $n_e$ in cm$^{-3}$, $B_{\parallel}$ in $\mu$G, $m$ indexes the cells along the LOS (from the observer at $s=0$ to the limit of the box $s=L$), and $\Delta s$ is the grid spacing in pc along that LOS. $B_{\parallel}>0$ towards the observer gives positive $\phi$.

To estimate $n_e$, we post-processed the numerical simulations once they reached a statistically steady state, accounting for the electron density's dependence on local physical conditions such as gas density, temperature, and the cosmic-ray ionization rate \citep{Wolfire2003, Bellomi2020, Bracco2022, Berat2026}. The corresponding electron column-density map gives
$\langle N_e\rangle = 2.7\times10^{18}\ \mathrm{cm}^{-2}$ and the standard deviation is $\sigma_{N_e}=1.0\times10^{17}\ \mathrm{cm}^{-2}$. 

We sampled $\phi\in[-10,10]$ rad m$^{-2}$ in steps of 0.25 rad m$^{-2}$, yielding 81 Faraday-depth channels. The corresponding rotation-measure spread function (RMSF) has a full width at half maximum (FWHM) of 1.3 rad m$^{-2}$. The main observable used throughout this work is the peak polarized intensity,
\begin{equation}
P_{\max}(x,y) = \max_{\phi} |F(x,y,\phi)|.
\end{equation}

Throughout this paper, depolarization canals denote narrow, elongated minima of $P_{\max}$ that appear as coherent low-intensity lanes in the final maps. Because they are identified through polarized-intensity contrast, their apparent width, depth, and continuity may be altered by the instrumental response, including missing large angular scales, finite angular and Faraday-depth resolution, channel averaging, and noise. An instrumental forward model is therefore required to separate intrinsic ISM morphology from structures introduced, enhanced, or erased by the observing setup.

\subsection{Interferometric filtering}
\label{Sec: Instrumental model}

The interferometric response was modeled as a spatial band-pass filter applied independently to each frequency channel of the Stokes $I$, $Q$, and $U$ cubes. An interferometer samples Fourier modes of the sky brightness according to its baseline distribution, with the shortest baselines setting the largest recoverable angular scales. Missing short spacings therefore suppress the lowest spatial wavenumbers. In Fourier space,
\begin{equation}
\begin{aligned}
\widetilde{I}_{\rm f}(\mathbf{k},\nu) &= H(\mathbf{k})\,\widetilde{I}(\mathbf{k},\nu),\\
\widetilde{Q}_{\rm f}(\mathbf{k},\nu) &= H(\mathbf{k})\,\widetilde{Q}(\mathbf{k},\nu),\\
\widetilde{U}_{\rm f}(\mathbf{k},\nu) &= H(\mathbf{k})\,\widetilde{U}(\mathbf{k},\nu).
\end{aligned}
\end{equation}
The transfer function $H$ is defined as
\begin{equation}
H(\mathbf{k}) =
\begin{cases}
1 & \text{if } k_{\rm min} \le |\mathbf{k}| \le k_{\rm max},\\
0 & \text{otherwise}.
\end{cases}
\end{equation}

Here $L_{\rm large}$ is the largest spatial scale retained by the filter, whereas $L_{\rm cut, hi}$ is the shortest retained scale. The corresponding Fourier cutoffs are $k_{\rm min}=1/L_{\rm large}$ and $k_{\rm max}=1/L_{\rm cut,hi}$. We fixed the high-$k$ cutoff to $L_{\rm cut, hi}=1$ pc, which represents 5.12 simulation cells, and considered four representative values of the large-scale cutoff. After filtering, we repeated Faraday tomography to obtain a new $P_{\max}$ map. We discuss the possibility of using a smoother filter instead of a top-hat filter in Appendix \ref{Sec: Appendix_filter}.

Only $L_{\rm large}$ was varied in the analysis. Decreasing $L_{\rm large}$ moves $k_{\rm min}$ to larger wavenumbers and removes an increasing fraction of the lowest spatial frequencies. The high-\(k\) cutoff was kept fixed throughout the analysis so that the effect of varying the removal of large spatial scales can be isolated.

\subsection{Canal extraction}
\label{Sec: Canal definition}

Canal extraction proceeded in two stages. First, a local-deficit map enhances minima in $P_{\max}$ relative to their local background. Second, we determined the canal centerlines and orientations from the local structure tensor.

\subsubsection{Local-deficit map}
\label{sec: Local-deficit map}
To compare the morphology of depolarization canals with the plane-of-sky magnetic field, we defined the local-deficit map
\begin{equation}
D(x,y) = \langle P_{\max}(x,y)\rangle_{\rm loc} - P_{\max}(x,y),
\end{equation}

where $\langle P_{\max}\rangle_{\rm loc}$ is an isotropic local average with an effective diameter of 5 pixels. Positive values of $D$ therefore highlight valleys relative to their local background. The deficit map was subsequently smoothed using an isotropic kernel with an effective diameter of 19 pixels,
\begin{equation}
D_{\rm s}(x,y)=\mathcal{S}_{19}[D](x,y),
\end{equation}

where $\mathcal{S}_{\ell}$ denotes a normalized local average over an isotropic circular support of effective diameter $\ell$ pixels. The operator $\mathcal{S}_{\ell}[X](x,y)$ averages the values of $X$ over the pixels contained in a disk centered on $(x,y)$.

The 5-pixel kernel defines the local background entering $D$, while the subsequent 19-pixel smoothing suppresses pixel-scale fluctuations that would otherwise fragment the canal centerlines or produce unstable local tangents. The 9-pixel kernel introduced below is applied only to the local tensor constructed from the gradients of $D_{\rm s}$. Although the adopted kernel sizes are not unique, modest variations do not significantly change either the extracted canal morphology or the statistical results presented below. We tested different kernel sizes in Appendix \ref{Sec: Appendix Robustness to canal-extraction parameters}.

The local-deficit map is itself a scale-selective spatial filter. Local-background subtraction suppresses slowly varying emission, while subsequent smoothing attenuates small-scale fluctuations, producing a band-pass-like response. The adopted support diameters correspond to approximately 0.98 and 3.71 pc, but these are neither sharp passband boundaries nor prescribed canal widths. Nevertheless, the extraction preferentially selects structures according to these scales. Although widths are measured directly on the unsmoothed $P_{\max}$ map, their centers and local normals are determined from the filtered deficit map, so the resulting width distribution remains subject to this selection. The prevalence of parsec-scale canals therefore cannot, by itself, establish a preferred physical width. Applying identical extraction parameters to every map provides a common detection rule, but does not eliminate its interaction with the changing spatial spectrum induced by instrumental filtering.

\subsubsection{Centerline extraction and orientation statistics}
\label{sec: Centerline extraction and orientation statistics}
The local structure tensor of $D_{\rm s}$ is defined following \citet{BigunGranlund1987} as
\begin{equation}
\mathbf{T}_{D_{\rm s}} =
\begin{pmatrix}
T_{xx} & T_{xy} \\
T_{xy} & T_{yy}
\end{pmatrix},
\end{equation}

with
\begin{equation}
\begin{aligned}
T_{xx} &= \mathcal{S}_{9}\!\left[(\partial_x D_{\rm s})^2\right],\\
T_{xy} &= \mathcal{S}_{9}\!\left[(\partial_x D_{\rm s})(\partial_y D_{\rm s})\right],\\
T_{yy} &= \mathcal{S}_{9}\!\left[(\partial_y D_{\rm s})^2\right].
\end{aligned}
\end{equation}

The first derivatives were computed using isotropic Gaussian derivative kernels, and the three gradient products were smoothed with the same isotropic 9-pixel kernel. Since $\mathbf{T}_{D_{\rm s}}$ is symmetric, its two eigenvalues are
\begin{equation}
\lambda_{\pm}
=
\frac{T_{xx}+T_{yy}\pm\sqrt{(T_{xx}-T_{yy})^2+4T_{xy}^2}}{2}.
\end{equation}

We identified $\ltan=\lambda_{-}$ and $\lgrad=\lambda_{+}$, with corresponding eigenvectors $\etan$ and $\egrad$. 
A pixel was retained on a depolarization-canal centerline when three conditions were satisfied. First, $D_{\rm s}$ must lie in the upper 10\% of the map, thereby selecting the deepest valleys together with the connected structures that remain visible by eye. We used the same 90th-percentile threshold for centerline extraction and connected-zone identification; these are two applications of a common threshold, not independent parameter choices. Second, the local tensor anisotropy must satisfy $\lgrad \ge 2\,\ltan$, ensuring that the selected structures are sufficiently elongated to define a stable tangent while remaining connected. Third, $D_{\rm s}$ must be a local maximum along $\vec{e}_{\rm grad}$. This final criterion reduces each valley to a one-pixel-wide centerline by retaining its middle and rejecting the two flanks.

Appendix~\ref{Sec: Appendix_controls} validates the method using two control maps: an isotropic random field with no preferred direction and a synthetic map of parallel bars with one imposed orientation. The canal orientation is
\begin{equation}
\theta_{\rm canal}(x,y) = \arctan\!\left(e_{\rm tan,y}(x,y), e_{\rm tan,x}(x,y)\right),
\end{equation}

where $\vec{\etan}=(e_{\textrm {tan},x},e_{\textrm{tan},y})$ is the local tangent unit vector of the selected canal line. The plane-of-sky magnetic-field orientation is measured from the LOS-averaged transverse field components,
\begin{equation}
\theta_{B_\perp}(x,y) =
\arctan\!\left(B_y(x,y),B_x(x,y)\right).
\end{equation}

Their relative orientation is quantified through the axial angle difference
\begin{equation}
\Delta\theta =
\left[
\theta_{\rm canal}-\theta_{B_\perp}+\frac{\pi}{2}
\right]_{\bmod \pi}
-\frac{\pi}{2},
\end{equation}

folded onto the interval $[-90^\circ,90^\circ]$. This folding explicitly accounts for the $\pi$ ambiguity of line orientations: parallel and anti-parallel configurations both correspond to $\Delta\theta=0^\circ$, while perpendicularity corresponds to $|\Delta\theta|=90^\circ$.

The width was measured directly on the unsmoothed $P_{\max}$ map. At each selected centerline pixel, we sampled $P_{\max}$ along $\boldsymbol{e}_{\perp}$ on both sides of the center, using bilinear interpolation with a spacing of 0.25 pixel out to 12 pixels. On each side, the local background $P_{{\rm bg},\pm}$ was defined as the median of the samples located between 8 and 12 pixels from the center. We determined the two linearly interpolated crossings of the side-dependent half-depth level,
\begin{equation}
P_{{\rm half},\pm} = P_{\max}(0) + \frac{P_{{\rm bg},\pm}-P_{\max}(0)}{2},
\end{equation}
and defined the canal width as
\begin{equation}
\label{eq: size canal}
w_{\rm FWHM}=u_{+}+u_{-},
\end{equation}
where $u_{+}$ and $u_{-}$ are the distances from the center to the corresponding half-depth crossings on either side. Profiles without a positive depth on both sides or without both crossings were discarded. The width assigned to each branch is the median of its valid local widths, and the value reported for each map is the median over all branches.

\subsubsection{Connected depolarized regions}

The unfiltered map contains not only thin canals but also broad depolarized regions. To capture this regime, we used the same smoothed local-deficit map $D_{\rm s}$ defined in Sect.~\ref{sec: Local-deficit map} and constructed the binary zone mask
\begin{equation}
Z(x,y)=
\begin{cases}
1, & D_{\rm s}(x,y)\geq D_{\rm s,thr},\\
0, & \mathrm{otherwise},
\end{cases}
\end{equation}
where $D_{\rm s,thr}$ is the 90th percentile of $D_{\rm s}$ in each map.

No additional smoothing was applied before thresholding. The zones were therefore identified directly from the same $D_{\rm s}=\mathcal{S}_{19}[D]$ map used in the centerline analysis. The 9-pixel smoothing introduced in Sect.~\ref{sec: Centerline extraction and orientation statistics} acts only on the gradient products entering the local structure tensor and does not enter the connected-zone extraction.

A connected depolarized zone, or equivalently a connected depolarized region, is defined as a single 8-connected component of this binary mask. Components with an area smaller than 12 pixels were rejected. The retained regions are therefore the connected depolarization structures that survive both the percentile threshold and the area cut.

Their morphology was characterized using the two-dimensional inertia-matrix method described in section~2 of \citet{Hennebelle2013}. From the inertia matrix, we derived $\lambda_{\min}$, $\lambda_{\max}$, the corresponding sizes $\mu_{\min}$ and $\mu_{\max}$, and the aspect ratio $\mu_{\min}/\mu_{\max}$; the full definitions are given in Appendix~\ref{Sec: Appendix_inertia}. Values close to unity correspond to approximately round regions, whereas smaller values indicate increasingly filamentary structures. These quantities are measured on the connected depolarized regions rather than on the one-pixel centerlines, whose minor inertia axis is nearly zero. We also compared the major inertia axis with $\vec{B}_\perp$ and measured the total number of regions and their median area.

\section{Results}
\label{Sec: Results}

All results in this section correspond to the geometry selected above, namely LOS $\perp \langle \vec{B} \rangle$, for which the ordered mean field lies almost entirely in the plane of the sky and $\langle\vec{B}_\perp\rangle \simeq \langle\vec{B}\rangle$. In Appendix~\ref{Sec: Appendix_parallel} we also study the case with LOS $\parallel \langle \vec{B} \rangle$. In the following, we first describe how the spatial filter modifies the Stokes emission and the resulting $P_{\max}$ morphology. We then quantify the transfer of power toward smaller spatial scales and, finally, examine how the depolarized regions fragment while retaining their preferred orientation with respect to the projected magnetic field.

\subsection{Instrumental filtering sharpens polarized structures}

\begin{figure*}[]
\centering
\includegraphics[width=\textwidth]{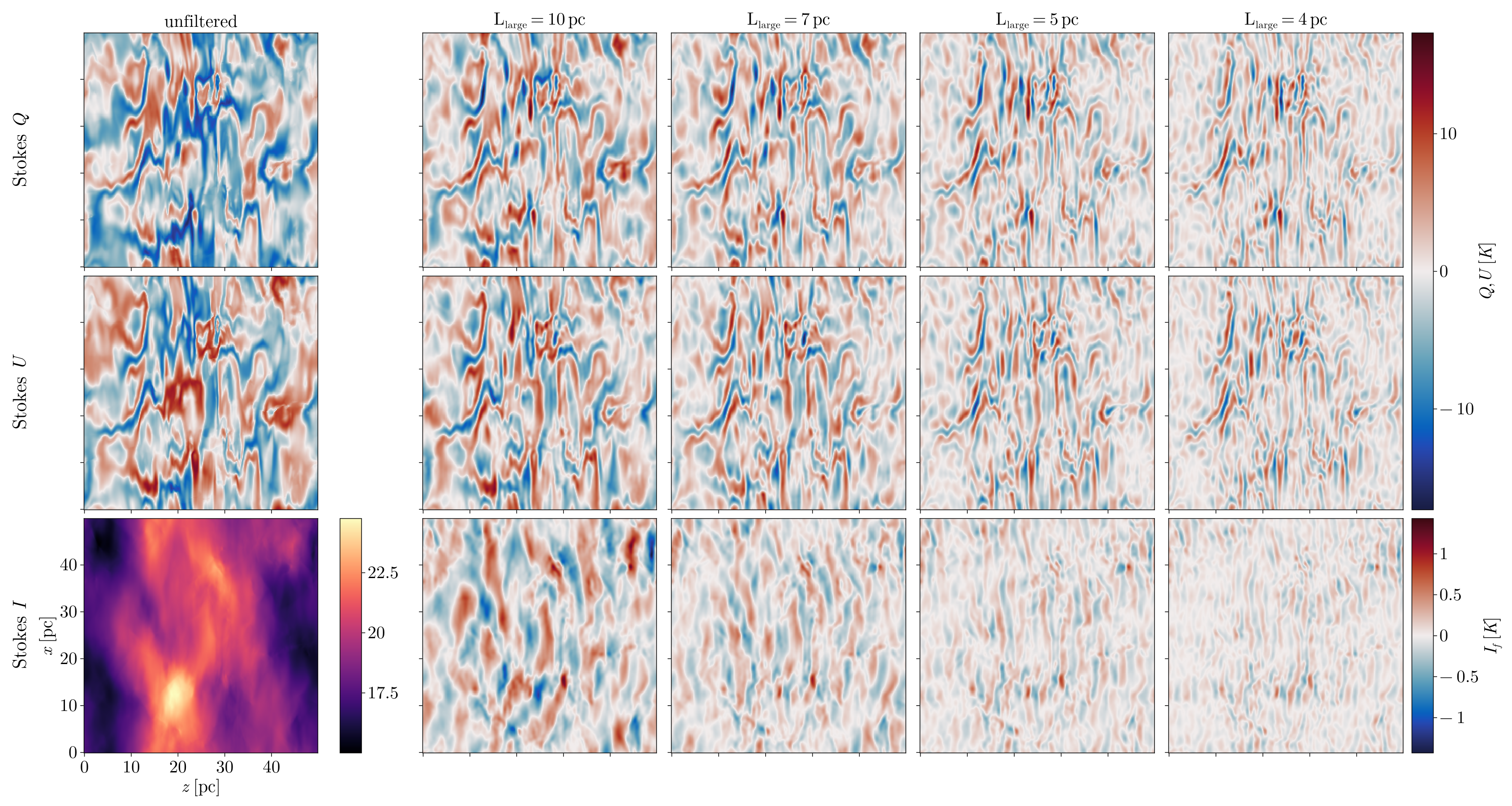}
\caption[Synchrotron Stokes maps before and after filtering]{Effect of the same 2D filter on the synchrotron Stokes maps at the representative frequency $\nu \approx 124.8$ MHz. The top two rows show Stokes $Q$ and $U$ in the unfiltered case
and for the four spatial filters considered, for
$\mathrm{LOS}\perp\langle B\rangle$. The bottom row shows the corresponding Stokes $I$ maps.  Note that Stokes I color bars for the unfiltered and filtered panels differ by orders of magnitude.}
\label{fig:qufiltermaps}
\end{figure*}

We applied the spatial filter to Stokes $I$, $Q$, and $U$ before Faraday tomography. Figure~\ref{fig:qufiltermaps} shows the unfiltered and filtered maps at the representative frequency $\nu \approx 124.8$ MHz. In Stokes $Q$ and $U$, the unfiltered maps contain broad sign-changing structures produced by Faraday rotation and extending over a large fraction of the field. Filtering strongly suppresses these large-scale patterns, leaving narrower residual fluctuations.

The same effect is present in Stokes $I$, but is considerably stronger. In the unfiltered cubes, synchrotron total intensity is strictly positive and dominated by broad, smooth emission that the spatial filter rapidly removes. The root-mean-square value (rms) of Stokes $I$ drops from 19.24 K to 0.170, 0.112, 0.078, and 0.047 K for $L_{\rm large}=10$, 7, 5, and 4 pc, respectively. These filtering scales correspond to 5.73, 4.01, 2.86, and 2.29$\circ$ when the simulation box is placed 100 pc from the observer. Figure 13 in \citet{VanEck2019} reports the largest angular scale at approximately 3.8$\circ$ for the LoTSS survey. The decrease in Stokes $I$ intensity is faster than in Stokes $Q$ and $U$, because Faraday rotation already transfers polarized emission to smaller angular scales \citep[e.g.,][]{Wieringa1993, Bracco2022}. This contrast is also apparent from the different color bars in Fig.~\ref{fig:qufiltermaps}.

\begin{figure*}[]
\centering
\includegraphics[width=\textwidth]{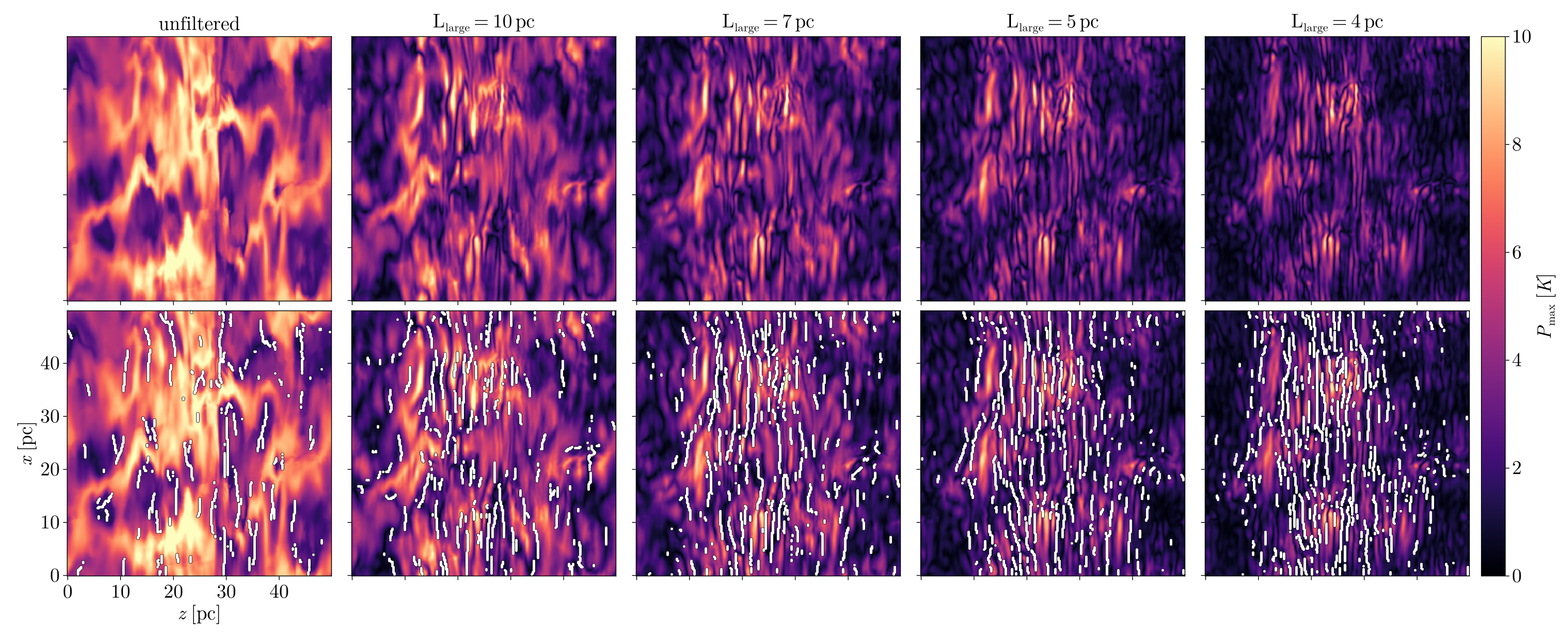}
\caption[$P_{\max}$ maps before and after filtering]{Final $P_{\max}$ maps before filtering and after the four spatial filters considered. The first row shows the maps alone. The second row shows the same maps with the extracted canal centerlines overlaid.}
\label{fig:pmaxmaps}
\end{figure*}

These changes propagate to the Faraday cubes and determine the morphology of the final $P_{\max}$ maps shown in Fig.~\ref{fig:pmaxmaps}. In the unfiltered case, the polarized-emission pattern is broad and continuous, with a limited number of narrow minima. Once the filter is applied, the mean polarized level decreases, the bright structures lose part of their large-scale background, and the valleys become thinner and more contrasted. The effect is strongest for $L_{\rm large}=5$ and 4 pc, for which broad minima split into several neighboring canal lines.

The second row of Fig.~\ref{fig:pmaxmaps} overlays the centerlines extracted from $D_{\rm s}$, allowing the detected canal skeleton to be compared directly with the underlying $P_{\max}$ morphology. The unfiltered map contains a network of broad depolarized regions rather than isolated thin canals. Filtering fragments these broad minima into narrower structures while preserving their preferred direction. The centerline analysis therefore traces a morphological sharpening that has already been produced by the spatial filtering.

\subsection{Filtering transfers power toward smaller spatial scales}

To quantify the fragmentation visible in Fig.~\ref{fig:pmaxmaps}, we measured one-dimensional power spectra along $\vec{B}_\perp$ and denoted the corresponding spatial wavenumber by $k_x$. For the present LOS $\perp \langle \vec{B} \rangle$, each map is defined in the sky plane $(x,y)$ and the projected field is predominantly oriented along $x$. We therefore proceeded row by row at fixed $y$: for each horizontal cut, we computed the one-dimensional Fourier transform along $x$, took its squared modulus, and averaged the resulting spectra over all $y$. For any two-dimensional map $P(x,y)$,
\begin{equation}
S_P(k_x) = \frac{1}{N_y}\sum_{y}\left|
\mathcal{F}^{\rm norm}_x\left[P(x,y)\right]\right|^2,
\end{equation}
where $\mathcal{F}^{\rm norm}_x$ denotes the discrete Fourier transform along the $x$ direction only, normalized by $N_x^{-1/2}$, and $N_y$ is the number of transverse cuts entering the average. We retained the $k_x=0$ mode and used the convention $k_x=1/L$, so that the spectral axis is expressed in pc$^{-1}$. In Appendix~\ref{Sec: Appendix_power_transfer}, the simpler notation $k$ is used for a generic one-dimensional Fourier variable.

\begin{figure}[!h]
\centering
\includegraphics[width=\columnwidth]{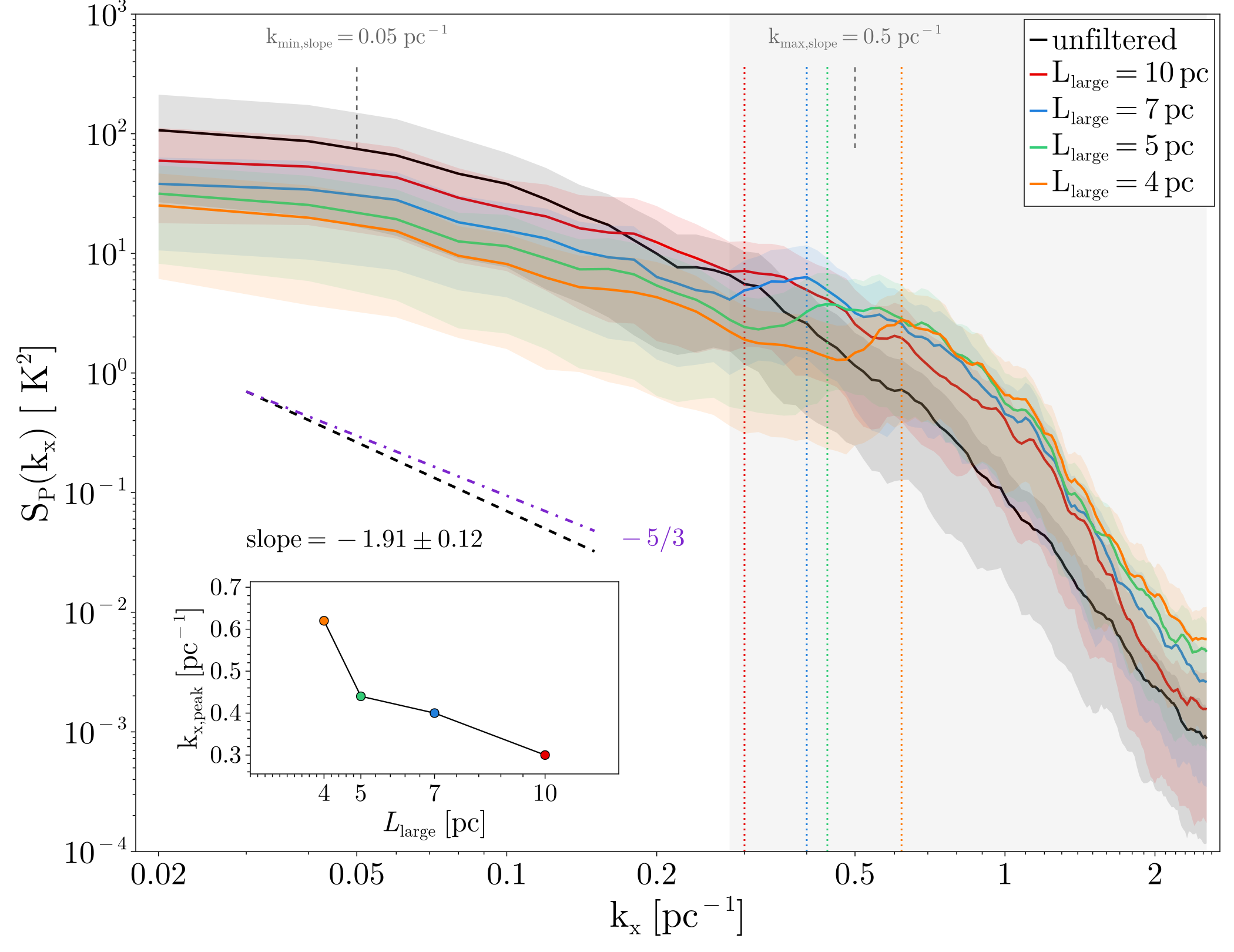}
\caption[$P_{\max}$ power spectra as a function of $k_x$]{Power spectra $S_P(k_x)$ of the $P_{\max}$ maps as a function of $k_x$ for the unfiltered case and for the four spatial filters considered. Here $k_x$ is the spatial wavenumber measured along $\vec{B}_\perp$, so the horizontal axis is expressed in pc$^{-1}$. The light-colored envelopes show the $\pm 1\sigma$ dispersion around the mean spectrum measured over all horizontal cuts. The gray window marks the range used to identify the main peak, and the dotted vertical lines show the corresponding $k_{x,\rm peak}$ values for the filtered curves. The gray dashed markers delimit the slope-fitting interval, from $k_{\min,\rm slope}=0.05$ to $k_{\max,\rm slope}=0.5$ pc$^{-1}$. The dashed segment indicates the fitted low-$k_x$ slope of the unfiltered spectrum, while the purple dashed line shows the Kolmogorov slope (-5/3). The inset shows the same peak positions as a function of $L_{\rm large}$.}
\label{fig:pmaxkx}
\end{figure}

The spectra measured on the $P_{\max}$ maps are shown in Fig.~\ref{fig:pmaxkx}. For readability, the mean spectrum and its $\pm1\sigma$ envelope were smoothed with a five-point running average in $\log S_P$ along $k_x$. We defined $k_{x,\rm peak}$ as the maximum of $S_P(k_x)$ searched over $k_x\ge 0.25$ pc$^{-1}$, that is, within the high-$k_x$ range highlighted in Fig.~\ref{fig:pmaxkx}. The Kolmogorov slope is shown for reference only, as the $P_{\max}$ power spectrum results from the nonlinear construction of polarized intensity after RM-synthesis and does not directly trace the underlying turbulent power spectrum.

We used the unfiltered spectrum as a reference curve and did not assign it a peak position. The peak occurs at approximately $0.30$, $0.40$, $0.44$, and $0.62\,{\rm pc}^{-1}$ for $L_{\rm large}=10$, 7, 5, and 4\,pc, respectively. The inset in Fig.~\ref{fig:pmaxkx} shows this systematic migration toward larger $k_x$ as $L_{\rm large}$ decreases, indicating that stronger removal of large-scale emission shifts the spectral feature toward smaller spatial scales.

The shift in characteristic scale is accompanied by a decrease in polarized amplitude. The mean $P_{\max}$ drops from 5.6 K in the unfiltered case to 1.9 K for the 4 pc filter. Instrumental filtering therefore changes both the amount of polarized power that survives and the spatial scale on which the final canal pattern is expressed. The progressive migration of $k_{x,\rm peak}$ is consistent with the visual fragmentation of the depolarized structures in Fig.~\ref{fig:pmaxmaps}.

\begin{table*}[!t]
\caption{Summary of spectral and morphological diagnostics.}
\label{tab:summary}
\centering
\small
\setlength{\tabcolsep}{4pt}
\renewcommand{\arraystretch}{1.25}
\resizebox{\textwidth}{!}{%
\begin{tabular}{@{}cccccccccc@{}}
\hline\hline
$L_{\rm large}$ &
$\theta_{\rm filt}(100\,\mathrm{pc})$ &
$k_{\rm min}$ &
$k_{x,\rm max}(P_{\max})$ &
$k_{x,\rm peak}(Q^2)/k_{x,\rm peak}(Q)$ &
$\langle P_{\max}\rangle$ &
$\langle P(\bar\nu)/I(\bar\nu)\rangle$ &
$N_{\rm zones}$ &
med.$w_{\rm FWHM}$ &
med.$|\Delta\theta|$ \\
{[pc]} &
{[deg]} &
{$[\mathrm{pc}^{-1}]$} &
{$[\mathrm{pc}^{-1}]$} &
{} &
{[K]} &
{} &
{} &
{[pc]} &
{[deg]} \\
\hline
unfiltered & $-$  & $-$  & $-$  & $-$  & 5.60 & 0.425 & $89_{-9}^{+9}$    & 2.35 & 8.51 \\
10         & 5.73 & 0.10 & 0.30 & 1.06 & 3.63 & 0.270 & $155_{-13}^{+13}$ & 2.34 & 8.37 \\
7          & 4.01 & 0.14 & 0.40 & 1.13 & 2.87 & 0.206 & $198_{-20}^{+21}$ & 1.95 & 6.94 \\
5          & 2.86 & 0.20 & 0.44 & 1.75 & 2.28 & 0.162 & $232_{-26}^{+26}$ & 1.80 & 6.63 \\
4          & 2.29 & 0.25 & 0.62 & 2.31 & 1.88 & 0.132 & $277_{-26}^{+26}$ & 1.60 & 7.30 \\
\hline
\end{tabular}%
}
\tablefoot{Summary of the diagnostics for all retained filter settings and the unfiltered reference, for the LOS along $y$. The columns give the angular filter scale at 100 pc, the lower cutoff $k_{\rm min}=1/L_{\rm large}$, the maximum of the displayed $P_{\max}$ spectrum in the search window $k_x\geq0.25\,\mathrm{pc}^{-1}$, the ratio of the $Q^2$ and $Q$ spectral peaks measured in the same window, the mean polarized amplitude, the spatially averaged polarization fraction, the number of connected depolarized zones $N_{\rm zones}$, the median canal width $\mathrm{med.}\,w_{\rm FWHM}$, computed as the median over branch-level median widths defined by Eq.~\ref{eq: size canal}, and the median canal--B-field offset. Here $\bar\nu=143.5\,\mathrm{MHz}$; $P$ is computed from the corresponding filtered or unfiltered Stokes maps, and $I$ is always the unfiltered total intensity. Zone counts include all 8-connected components of the thresholded $D_s$ map, before the minimum-area cut. Their uncertainties span the 16th--84th percentiles of 4000 spatial block bootstrap replicates using $64\times64$-pixel blocks (12.5 pc per side), with fixed extraction parameters. These intervals are conditional on the observed map. Median widths are computed only over canal branches with valid two-sided half-depth measurements.}
\end{table*}
\subsubsection{Origin of the transfer toward higher spatial frequencies}
The spectral shift can be understood from the nonlinear construction of polarized intensity. Let $X_{\rm f}$ denote either filtered linear-polarization Stokes parameter, $Q_{\rm f}$ or $U_{\rm f}$. In Fourier space, the square of the filtered field obeys
\begin{equation}
\widehat{X_{\rm f}^2}(k) =
\int \widehat{X}(q)\,\widehat{X}(k-q)\,H(q)\,H(k-q)\,dq,
\label{eq:x2conv}
\end{equation}
up to the convention-dependent overall normalization. The squared map is therefore the self-convolution of the filtered spectrum. If the filter isolates a narrow range of spatial frequencies, the convolution transfers power toward larger $|k|$ and can produce a peak near twice the original wavenumber. The same argument applies to both Stokes parameters.

The polarized amplitude $P=\sqrt{Q^2+U^2}$ behaves differently because it follows the envelope generated jointly by the filtered $Q$ and $U$ parameters. Since $Q$ and $U$ are the real and imaginary parts of the complex polarization, a single sinusoidal phase pattern does not generate a corresponding sinusoidal pattern in $P$. Consequently, the spectrum of $P$ gains power at large $k_x$ without following a fixed harmonic relation with either $Q$ or $Q^2$. The complete derivation, including the single-mode limit, the support of the convolution, and the case of $P$, is given in Appendix~\ref{Sec: Appendix_power_transfer}.

Table~\ref{tab:summary} provides a numerical illustration of this spectral transfer in the squared Stokes fields. For the 10 and 7 pc filters, the ratio $k_{x,\rm peak}(Q^2)/k_{x,\rm peak}(Q)$ remains close to unity, so the peak in the $Q^2$ spectrum is not clearly separated from that of $Q$. The ratio increases at 5 pc and reaches 2.31 at 4 pc, where the squared spectrum approaches the factor-of-two shift expected in the narrow-band limit. The same qualitative behavior is recovered for Stokes $U$, with filter-dominated, mixed, and intrinsic regimes. This transfer toward higher $k_x$ is therefore already present in the squared Stokes parameters before defining $P_{\max}$.

\subsection{Filtering fragments depolarized regions but preserves magnetic alignment}

\begin{figure}[!htbp]
\centering
\includegraphics[width=\columnwidth]{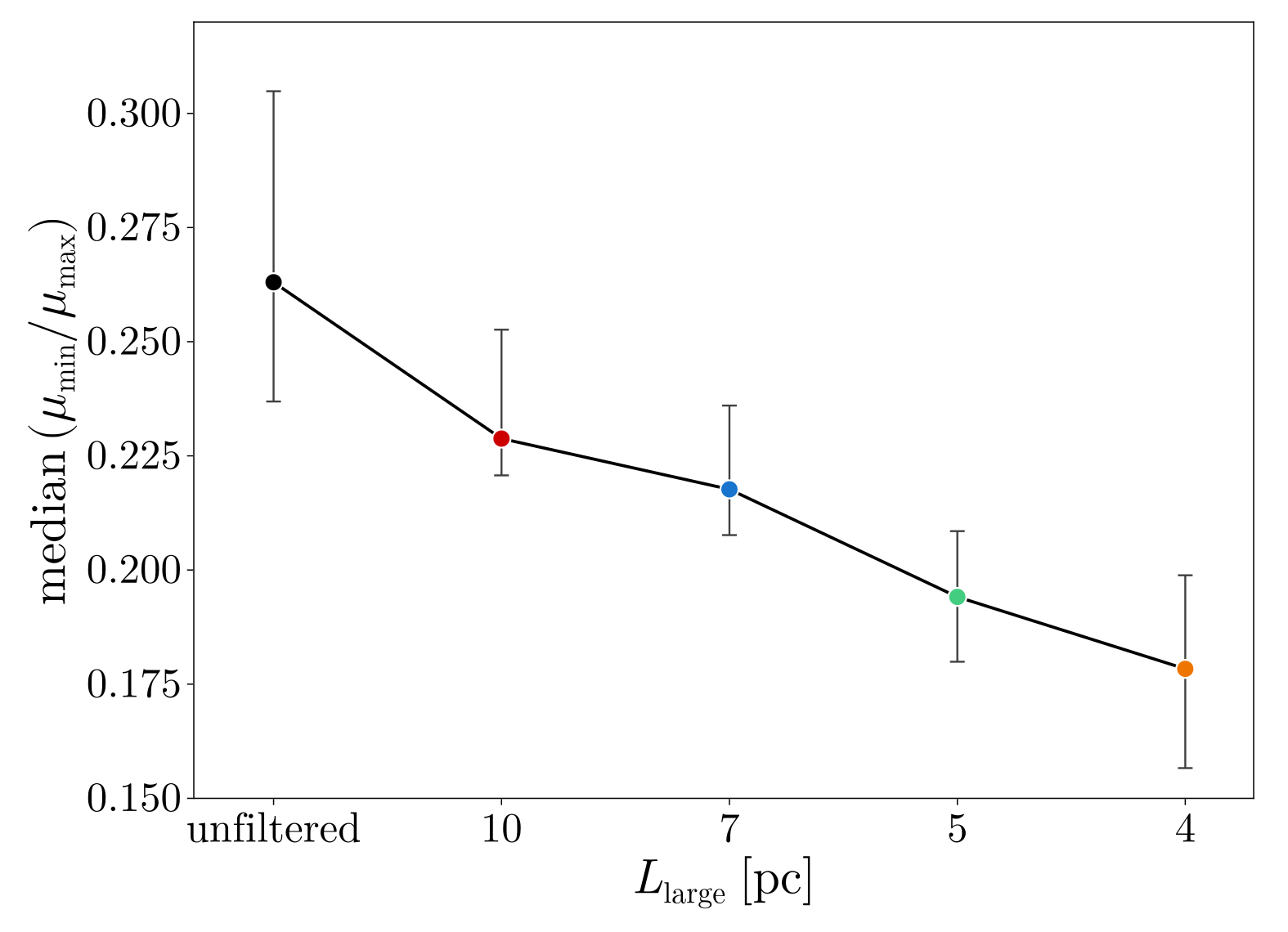}
\caption[Median aspect ratio as a function of filtering]{Median inertia-axis ratio, $\mu_{\min}/\mu_{\max}$, of connected depolarized zones as a function of the filter setting, for the unfiltered map and $L_{\rm large}=10,\,7,\,5,$ and $4$ pc. Points show the median over zones containing at least 12 pixels, extracted using the 90th-percentile threshold of \(D_s\) and a circular smoothing-support diameter of 19 pixels. Error bars span the 16th–84th percentiles of 4000 spatial block bootstrap replicates.}
\label{fig:aspectratio_smoothing}
\end{figure}

The map and spectral analyses both indicate that filtering progressively breaks broad depolarized structures into narrower features. We quantified this change using the connected depolarized zones and their geometry. The aspect-ratio measurements are based on the fiducial $19\times19$ smoothing applied to $D$ to construct $D_{\rm s}$. The connected zones were then extracted directly from the thresholded $D_{\rm s}$ map. Figure~\ref{fig:aspectratio_smoothing} shows the median $\mu_{\min}/\mu_{\max}$ for this reference choice, together with the dispersion measured across the retained zones.

\begin{figure}[!htbp]
\centering
\includegraphics[width=\columnwidth]{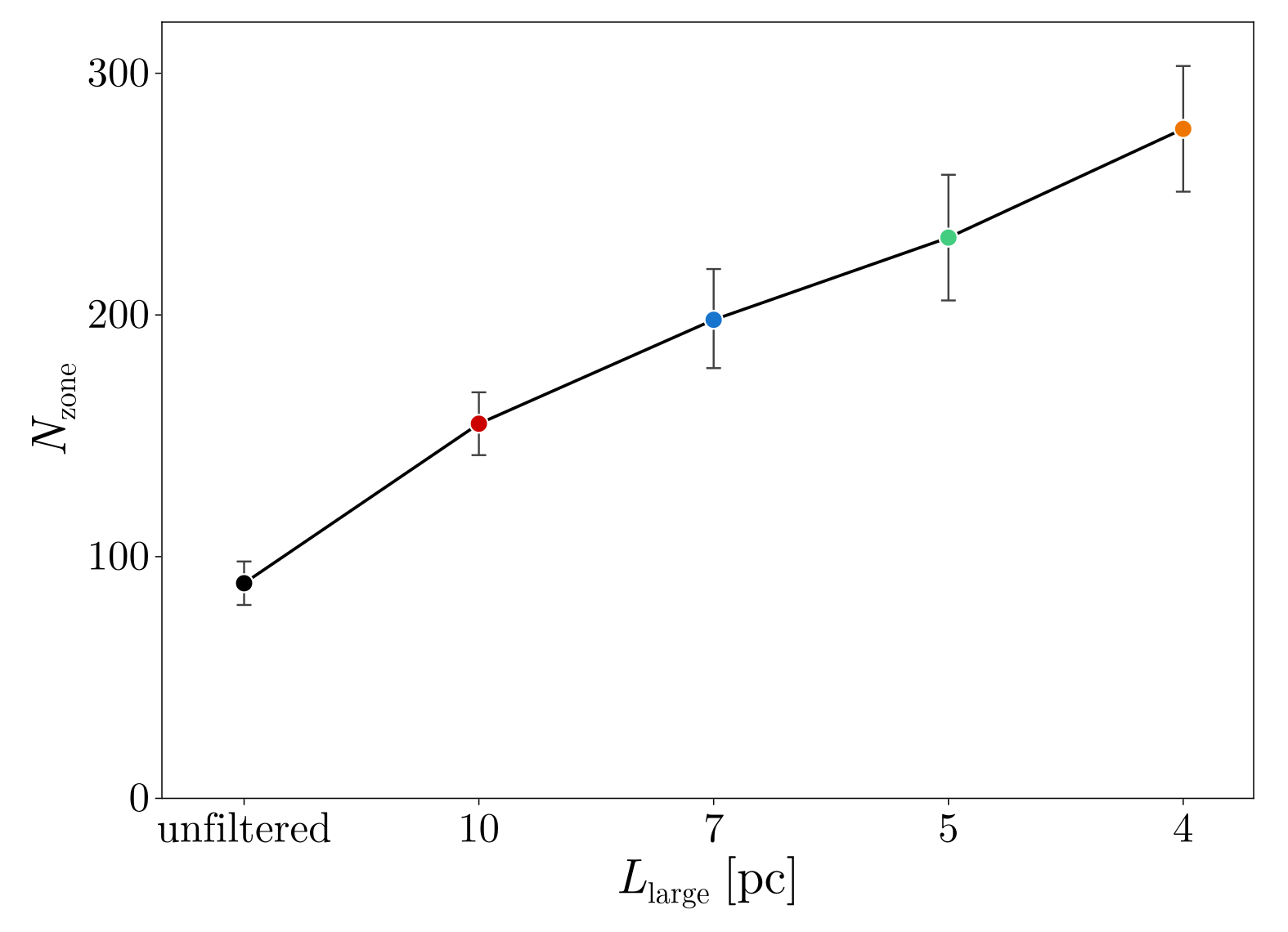}
\caption[Number of depolarized zones as a function of filtering]{Number of connected depolarized zones, $N_{\rm zone}$, as a function of the filter setting, for the unfiltered map and $L_{\rm large}=10,\,7,\,5,$ and 4 pc. Each zone is one 8-connected component of the thresholded \(D_s\) map. Error bars span the 16th–84th percentiles of 4000 spatial block bootstrap replicates.}
\label{fig:zonecount}
\end{figure}

Filtering increases the number of connected depolarized zones. As shown in Fig.~\ref{fig:zonecount}, $N_{\rm zone}$ rises from 89 without filtering to 155, 198, 232, and 277 for $L_{\rm large}=10$, 7, 5, and 4 pc, respectively. Among zones retained above the minimum-area cut of 12 pixels, the median area decreases from 57 pixels to 41.5, 36, 27, and 26 pixels. Their surface filling fraction decreases from 9.8\% to 8.9\%, while their number changes from 59 to 96, 101, 131, and 127. These measurements indicate that filtering fragments the thresholded depolarized mask into more numerous, smaller connected regions.

The connected regions become progressively more elongated across the selected filter sequence. Using the inertia-matrix definition introduced in Sect.~\ref{Sec: Canal definition}, the median aspect ratio $\mu_{\min}/\mu_{\max}$ decreases from 0.263 without filtering to 0.229, 0.218, 0.194, and 0.178 for $L_{\rm large}=10$, 7, 5, and 4 pc, respectively. The median branch width, measured at half-depth according to Eq.~\ref{eq: size canal}, changes from 2.35 pc without filtering to 2.34, 1.95, 1.80, and 1.60 pc across the same sequence. Thus, the branch width is nearly unchanged at 10 pc and decreases at smaller filtering cutoffs. These measurements describe changes in both the global shape of connected regions and the transverse width of individual branches, conditional on the adopted extraction procedure.

Despite this progressive fragmentation, the preferred canal orientation remains closely tied to the projected magnetic field. The last column of Table~\ref{tab:summary} shows that the median offset between the detected canal orientation and $\vec{B}_\perp$ remains small across all filtering states, with median values between $6.63^\circ$ and $8.37^\circ$. Thus, filtering sharpens and multiplies the canal network without erasing the magnetic anisotropy already present in the projected field. The additional canals created by interferometric filtering can therefore retain information about the orientation of the resolved-out magnetized structures.

\FloatBarrier

\section{Discussion}
\label{Sec: Discussion}
The results presented above show that interferometric filtering substantially modifies the morphology of depolarization canals, fragmenting broad depolarized regions into thinner and more numerous structures while preserving their preferred orientation. In this section, we discuss the implications of these findings from three complementary perspectives. We first examine which conclusions arise from the simplified instrumental model adopted here and to what extent they are expected to apply to real interferometric observations. We then discuss the physical connection between the filtered polarized morphology and the underlying magnetic-field structure. Finally, we consider the observational interpretation of depolarization canals and the main limitations of the present analysis.
\subsection{What interferometric filtering changes}

This study isolates one mechanism: the removal of large spatial scales from the same synthetic synchrotron cube and the propagation of that controlled filtering through $Q$, $U$, Faraday tomography, and the final canal diagnostics. We therefore adopt an idealized Fourier-space transfer function rather than generating visibilities and imaging them with the Common Astronomy Software Applications \citep[\texttt{CASA};][]{CASATeam2022}. A full \texttt{CASA}-based workflow would be appropriate for instrument-specific predictions, but it would introduce several array-dependent effects simultaneously, including discrete $uv$ sampling, time and frequency averaging, weighting, gridding, deconvolution, and the restoring beam. These ingredients are essential when the goal is to model a particular interferometer, but they are not required for the narrower question addressed here: whether the loss of low-$k$ modes alone can reshape the depolarization-canal network. The present filter should therefore be interpreted as a toy model of the largest-scale part of the interferometric response, rather than as a substitute for a full end-to-end synthetic observation.

The synthetic maps show that missing short spacings alter not only the amplitude of the polarized signal but also its morphology. In our setup, filtering lowers the mean level of $P_{\max}$, removes part of the extended polarized background surrounding the depolarization regions, and increases the relative contribution of the small-scale structures that remain. This explains why the $P_{\max}$ power spectrum may preserve a similar low-$k_x$ slope while gaining power at larger $k_x$.

Appendices~\ref{Sec: Appendix_morecube} and \ref{Sec: Appendix_noFaraday} test the robustness of this interpretation in two complementary ways. First, the filtered $P_{\max}$ and zone-count analyses were repeated on a second cube from the same simulation suite, recovering the same broad fragmentation trend for the same LOS geometry. Second, the same zone and centerline analyses were applied to synchrotron cubes generated in a dedicated \texttt{MOOSE} run with Faraday rotation disabled. Starting from those $Q_\nu$ and $U_\nu$ cubes, we applied the same two-dimensional transfer function and recomputed $P_{\max}$. Even in this control case, filtering fragments broad minima into a larger number of narrow structures. These tests support the conclusion that the transfer function itself contributes to the increase in the number of detected depolarization features.

Although the exact numerical values depend on the simplified transfer function adopted here, the underlying mechanism is expected to be generic. Any polarimetric interferometer with missing short spacings removes part of the largest angular scales. Similar morphological reshaping can therefore occur from meter to millimeter wavelengths (see Appendix~\ref{Sec: Appendix_dust353}), provided that the relevant transfer function is evaluated for the instrument under consideration.

Some caution applies to the peak of the $P_{\max}$ power spectrum. In an observed data set, a peak at a given $k_x$ cannot be mapped directly onto a unique physical gas scale. In the synthetic maps, the position of the peak depends on the filtering regime. For the 10 and 7 pc filters, the intrinsic structure still determines the dominant peak, whereas for the 5 and 4 pc filters the transfer function shifts it toward larger $k_x$. Appendix~\ref{Sec: Appendix_power_transfer} shows that filtering and the nonlinear combinations of the Stokes fields mix Fourier modes and generate a new amplitude envelope. The measured peak therefore traces the scale at which the filtered polarized pattern retains most of its contrast, rather than necessarily the scale of one underlying gas structure. Its interpretation must begin with the instrumental response and the construction of the observable before being extended to the magnetized ISM.

\subsection{Physical interpretation and limitations}

The canals themselves must be interpreted with care. In the unfiltered maps, the dominant structures are broad depolarized regions rather than already-formed one-pixel canals. The narrow canals that emerge after filtering are sharpened imprints of these larger regions. A thin observed canal therefore does not necessarily correspond to a physically thin gas structure. Instrumental response may set part of its apparent width and contrast. This is consistent with the view that depolarization canals often trace interfaces in polarization angle or Faraday depth and may be enhanced by beam and transfer-function effects rather than by isolated gas filaments alone.

The persistence of one dominant canal direction after filtering also constrains the field geometry. For the LOS considered here, the ordered component of $\vec{B}_\perp$ remains geometrically coherent relative to the turbulent fluctuations. This conclusion is specific to the selected configuration, in which the mean magnetic field already projects strongly onto the plane of the sky. If the projected field were more tangled, or if the mean field were less closely aligned with the sky plane, filtering could still fragment the map but would not necessarily preserve a single family of mutually parallel minima across the full field. The preferred direction is therefore intrinsic to the projected magnetic geometry; the transfer function changes its visibility but does not create it.

To investigate the physical origin of the preferential orientation of the depolarization canals, we examined their relation to the local magnetic-field morphology, considering both the LOS and plane-of-sky components of the field. These tests reveal only a relatively weak correspondence with the local magnetic structure: we do not find a significantly stronger association with the LOS component than with the plane-of-sky component, and the correlation with the local projected field remains modest. The clearest signature is instead the preferential alignment of the canals with the mean projected magnetic-field direction, quantified by the median $|\Delta\theta|$. This suggests that the anisotropy of the canal network is more closely related to the large-scale organization imposed by the magnetic field than to the detailed local morphology of its individual components. Interferometric filtering can therefore enhance anisotropic structures already imprinted in the polarized emission by the magnetized ISM, making their preferential orientation with respect to the ordered field more apparent. It provides a connection with observational studies reporting statistical alignments between depolarization canals and independent tracers of the plane-of-sky magnetic field, such as starlight polarization and polarized thermal dust emission \citep{Turic2021, Erceg2024a, Erceg2024b}. Establishing the physical origin of this alignment in greater detail, including its dependence on magnetic-field geometry and turbulent conditions, will require a broader set of MHD simulations and will be investigated in future work.

The extraction method is also part of this interpretation. A boundary-based mask selects both flanks of each depolarization valley and therefore mixes edge and centerline geometry. Our procedure instead identifies connected depolarized regions in $D_{\rm s}$ and extracts one-pixel centerlines from their local tensor geometry. This provides a more direct correspondence between the structures seen in the maps and the quantities used in the orientation statistics.

Three limitations should nevertheless be kept in mind. First, the canal definition depends on specific methodological choices, in particular the isotropic kernels with effective diameters of 5, 19, and 9 pixels. We tested these choices, but they remain part of the extraction procedure. Second, we intentionally idealize the transfer function. A direct comparison with a particular observed data set still requires an array-specific synthetic observation, for example through visibility-domain sampling and the corresponding imaging pipeline. Third, this paper isolates the instrumental contribution to the morphology but does not determine the physical origin of the underlying depolarized regions themselves. That question will be addressed in a separate study.

\section{Conclusion}
\label{Sec: Conclusion}

We investigated how a simplified interferometric transfer function reshapes synthetic synchrotron observables in a reference MHD simulation viewed along LOS $\perp \langle \vec{B} \rangle$. Appendix~\ref{Sec: Appendix_morecube} extends the analysis with a compact filtered-map and zone-count test on a second cube from the same simulation suite. The aim was to isolate the morphological imprint of missing large spatial scales from the intrinsic organization of the polarized emission. Our main conclusions are as follows:

\begin{itemize}

\item Spatial filtering suppresses the smooth synchrotron background in Stokes $I$, leaving weak residual fluctuations. The polarized signal is also reduced: the mean $P_{\max}$ decreases from 5.6 K in the unfiltered map to 3.6, 2.9, 2.3, and 1.9 K for $L_{\rm large}=10$, 7, 5, and 4 pc.

\item Filtering also redistributes polarized power across spatial scales. For the most restrictive filters, the $P_{\max}$ spectrum gains power at larger $k_x$ and its characteristic peak shifts with the filtering regime. In this setup, the peak is therefore not a direct tracer of a unique intrinsic gas scale, but results from the combination of the intrinsic polarized structure, the transfer function, and the nonlinear construction of $P_{\max}$.

\item The morphological response is substantial. In the unfiltered map, the dominant features are broad depolarized regions. As $L_{\rm large}$ decreases, these regions fragment into a denser network of narrower and more elongated structures: the raw zone count increases from 89 to 277, the median zone area decreases from 57 to 26 pixels, the characteristic inertia-matrix sizes shift to smaller values (Fig.~\ref{fig:aspectratio_smoothing}), and the median canal width decreases from 2.35 pc to 1.60 pc (Table~\ref{tab:summary}), with the narrowest structures approaching the effective high-$k$ cutoff of the filtering model and numerical dissipation scale.

\item Despite the strong morphological reshaping induced by spatial filtering, the depolarization canals remain preferentially aligned with the mean projected magnetic field, with median values of $|\Delta\theta|$ between $6.63^\circ$ and $8.37^\circ$ across the full filtering sequence. The instrumental transfer function therefore preserves the large-scale magnetic anisotropy imprinted on the polarized emission, while increasing the fragmentation and the number of canal intersections across the dominant direction.

\item Narrow and highly contrasted depolarization canals do not necessarily correspond to intrinsically narrow physical structures in the gas. In these synthetic maps, they arise as the filtered imprint of broader depolarized regions, whose contrast and fragmentation increase when we remove the large-scale polarized background.

\end{itemize}

Our results suggest that interferometric spatial filtering should be regarded as an integral part of the physical interpretation of polarized synchrotron observations, rather than merely as an observational limitation. Missing large angular scales can substantially reshape the morphology of polarized emission, fragment broad depolarized regions into narrow depolarization canals, and modify the apparent characteristic scales of the signal, while preserving the underlying large-scale magnetic-field geometry. Filtering does not generate a random network of depolarization canals but reveals anisotropy associated with the mean magnetic-field orientation. These results are particularly interesting in the context of future quantitative studies of polarization surveys in the Square Kilometre Array era, where increasingly sensitive wide-field interferometric observations will probe the magnetized ISM over an unprecedented range of spatial scales.

\begin{acknowledgements}
We thank the referee for the very useful comments, which have greatly improved the paper and prompted follow-up analyses. We thank the consortium and European Research Council (ERC) synergy grant ECOGAL (grant 855130) for their financial support, and members for their contribution through insightful ideas and remarks.
\end{acknowledgements}

\bibliographystyle{aa}
\bibliography{refs}

\appendix

\section{Robustness to canal-extraction parameters}
\label{Sec: Appendix Robustness to canal-extraction parameters}

We assessed the robustness of the canal statistics by varying the detection threshold ($p_{\rm threshold}=85$, 90, and 95\%), the smoothing scale ($\ell_{\rm smooth}=13$, 19, and 25 pixels), and the minimum retained area ($A_{\min}=8$, 12, and 20 pixels), yielding 27 parameter combinations. Table~\ref{tab:extraction_parameter_combinations} lists all combinations considered and identifies the fiducial extraction adopted throughout the main analysis, $(p_{\rm threshold},\ell_{\rm smooth},A_{\min}) =(90 \%,19\,{\rm pixels},12\,{\rm pixels})$.

The minimum-area $A_{\min}$ criterion and the smoothing support describe different quantities. The 19-pixel smoothing diameter corresponds to a discrete circular support containing 253 pixels, whereas the adopted minimum component area is 12 pixels (0.46 pc$^2$), approximately 4.7\% of that support. Thresholding a smoothed field can produce connected regions substantially smaller than the smoothing footprint. The area cut therefore removes small excursion-set components. To assess its influence beyond the previously tested range, we varied $A_{\min}$ from 1 to 253 pixels while holding the smoothing and percentile threshold fixed. For the unfiltered, 10, 7, 5 and 4 pc maps, respectively, the retained counts decrease from $(59,96,101,131,127)$ at $A_{\min}=12$ to $(42,54,57,56,53)$ at 32 pixels and $(35,43,38,34,31)$ at 50 pixels. The excess of retained components relative to the unfiltered map thus weakens as the minimum area increases; at 50 pixels, the 5 and 4 pc maps contain fewer retained components than the unfiltered map. This indicates that the excess counts under stronger instrumental filtering predominantly involve small connected components. We distinguish these retained counts from the raw component counts, which are measured before the area cut and are therefore independent of $A_{\min}$.

\begin{figure*}[!h]
    \centering
    \includegraphics[width=\textwidth]
    {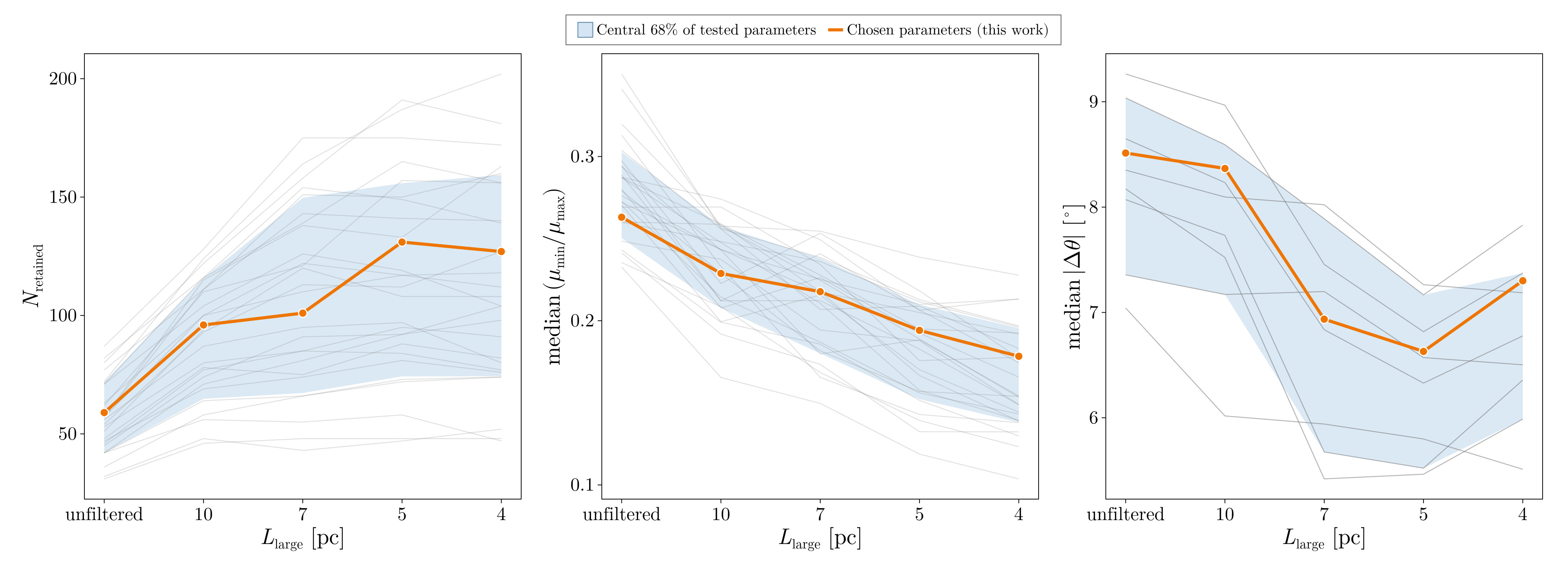}
    \caption{Robustness of the extracted structures with respect to the
    extraction parameters.}
    \label{fig:extraction_robustness}
\end{figure*}

Figure~\ref{fig:extraction_robustness} shows the resulting diagnostic sequences as a function of $L_{\rm large}$. The thin blue curves correspond to the individual parameter combinations, the blue shaded region spans their 16th--84th percentiles, and the orange curve shows the fiducial extraction. To quantify the agreement between the different extractions and the fiducial result, we computed the coefficient of determination $R^2$ between each diagnostic sequence and the corresponding fiducial sequence across the five filtering states. For each parameter combination $j$, $R^2(X_j,X_{\rm fid})$ is obtained from an ordinary least-squares linear regression with an intercept, fitted between the five values of $X_j$ and the corresponding fiducial values $X_{\rm fid}$ across the filtering sequence. We then defined
\begin{equation}
R_{\min}^{2} = \min_j \left[ R^{2} \left(X_j,X_{\rm fid}\right) \right],
\end{equation}
where $X_j$ denotes the five-point diagnostic sequence obtained for parameter combination $j$, and $X_{\rm fid}$ denotes the corresponding sequence obtained with the fiducial extraction.

The values $R_{\min}^{2}=0.75$, and 0.98 for the median aspect ratio and the median canal--field misalignment, respectively, show that their trends are robust against moderate variations of the extraction parameters. In particular, stronger filtering consistently produces more elongated structures and a larger number of canal crossings. By contrast, $R_{\min}^{2}=0.31$ for $N_{\rm retained}$ indicates that the absolute number of detected zones is substantially more sensitive to the extraction settings. The zone count should therefore be interpreted primarily as a qualitative fragmentation diagnostic, rather than as a robust absolute quantity.

\begin{table}[!t]
\caption{Extraction-parameter combinations for depolarization-canal extraction.}
\label{tab:extraction_parameter_combinations}
\centering
\scriptsize
\setlength{\tabcolsep}{3.5pt}
\renewcommand{\arraystretch}{1.05}
\begin{tabular}{@{}ccccccc@{}}
\hline\hline
Test
& $p_{\rm threshold}$
& $\ell_{\rm smooth}$
& $A_{\min}$
& \multicolumn{3}{c}{$R^2$ relative to test 14} \\
\cline{5-7}
& [\%] & [pix] & [pix] & $N_{\rm retained}$ & $\widetilde{|\Delta\theta|}$ & $\widetilde{\rm AR}$ \\
\hline
1 & 85 & 13 & 8 & 0.816 & 0.517 & 0.838 \\
2 & 85 & 13 & 12 & 0.722 & 0.517 & 0.850 \\
3 & 85 & 13 & 20 & 0.556 & 0.517 & 0.964 \\
4 & 85 & 19 & 8 & 0.951 & 0.917 & 0.915 \\
5 & 85 & 19 & 12 & 0.967 & 0.917 & 0.968 \\
6 & 85 & 19 & 20 & 0.872 & 0.917 & 0.878 \\
7 & 85 & 25 & 8 & 0.933 & 0.967 & 0.865 \\
8 & 85 & 25 & 12 & 0.853 & 0.967 & 0.934 \\
9 & 85 & 25 & 20 & 0.682 & 0.967 & 0.995 \\
10 & 90 & 13 & 8 & 0.810 & 0.434 & 0.907 \\
11 & 90 & 13 & 12 & 0.780 & 0.434 & 0.941 \\
12 & 90 & 13 & 20 & 0.579 & 0.434 & 0.999 \\
13 & 90 & 19 & 8 & 0.997 & 1.000 & 0.942 \\
\textbf{14} & \textbf{90} & \textbf{19} & \textbf{12} & \textbf{1.000} & \textbf{1.000} & \textbf{1.000} \\
15 & 90 & 19 & 20 & 0.904 & 1.000 & 0.931 \\
16 & 90 & 25 & 8 & 0.820 & 0.962 & 0.882 \\
17 & 90 & 25 & 12 & 0.855 & 0.962 & 0.952 \\
18 & 90 & 25 & 20 & 0.693 & 0.962 & 0.973 \\
19 & 95 & 13 & 8 & 0.945 & 0.477 & 0.981 \\
20 & 95 & 13 & 12 & 0.911 & 0.477 & 0.970 \\
21 & 95 & 13 & 20 & 0.332 & 0.477 & 0.979 \\
22 & 95 & 19 & 8 & 0.937 & 0.991 & 0.904 \\
23 & 95 & 19 & 12 & 0.952 & 0.991 & 0.881 \\
24 & 95 & 19 & 20 & 0.777 & 0.991 & 0.907 \\
25 & 95 & 25 & 8 & 0.875 & 0.961 & 0.822 \\
26 & 95 & 25 & 12 & 0.935 & 0.961 & 0.865 \\
27 & 95 & 25 & 20 & 0.776 & 0.961 & 0.957 \\
\hline
\end{tabular}
\tablefoot{Extraction-parameter combinations used to test the robustness of the measured trends for the unfiltered map and the physically calibrated 10, 7, 5 and 4 pc filters, with Faraday rotation and a small-scale cutoff of 1 pc. Test 14, highlighted in bold, corresponds to the reference extraction adopted throughout the main analysis. Here $p_{\rm threshold}$ is the percentile threshold applied to $D_{\rm s}$, $\ell_{\rm smooth}$ is the smoothing width, and $A_{\min}$ is the minimum connected-zone area. The last three columns give the coefficients of determination relative to the trends obtained with the reference extraction for the number of retained connected zones, the median absolute relative-orientation angle, and the median aspect ratio.}
\end{table}
\section{Validation tests}
\label{Sec: Appendix_controls}

\subsection{Local-structure-tensor controls}

We tested the local-structure-tensor step on two control maps. The first is an isotropic random map constructed from Gaussian noise smoothed with an isotropic Gaussian kernel. The second is a synthetic map of parallel depolarization bars, for which the preferred direction is imposed by construction. In both cases, we applied the same tensor-based centerline extraction as in Sect.~\ref{Sec: Canal definition} and retained only selected pixels that also belong to the low-intensity part of the map. This more closely reproduces the main application, because the method is intended to trace depolarization valleys rather than bright structures.

Because these controls are finite maps, pixels near the boundaries have incomplete neighborhoods for local averages and angle measurements. Residual departures from the ideal reference distributions can therefore arise near the edges even when the method itself does not introduce a preferred physical direction.

\begin{figure}[!htbp]
\centering
\includegraphics[width=\columnwidth]{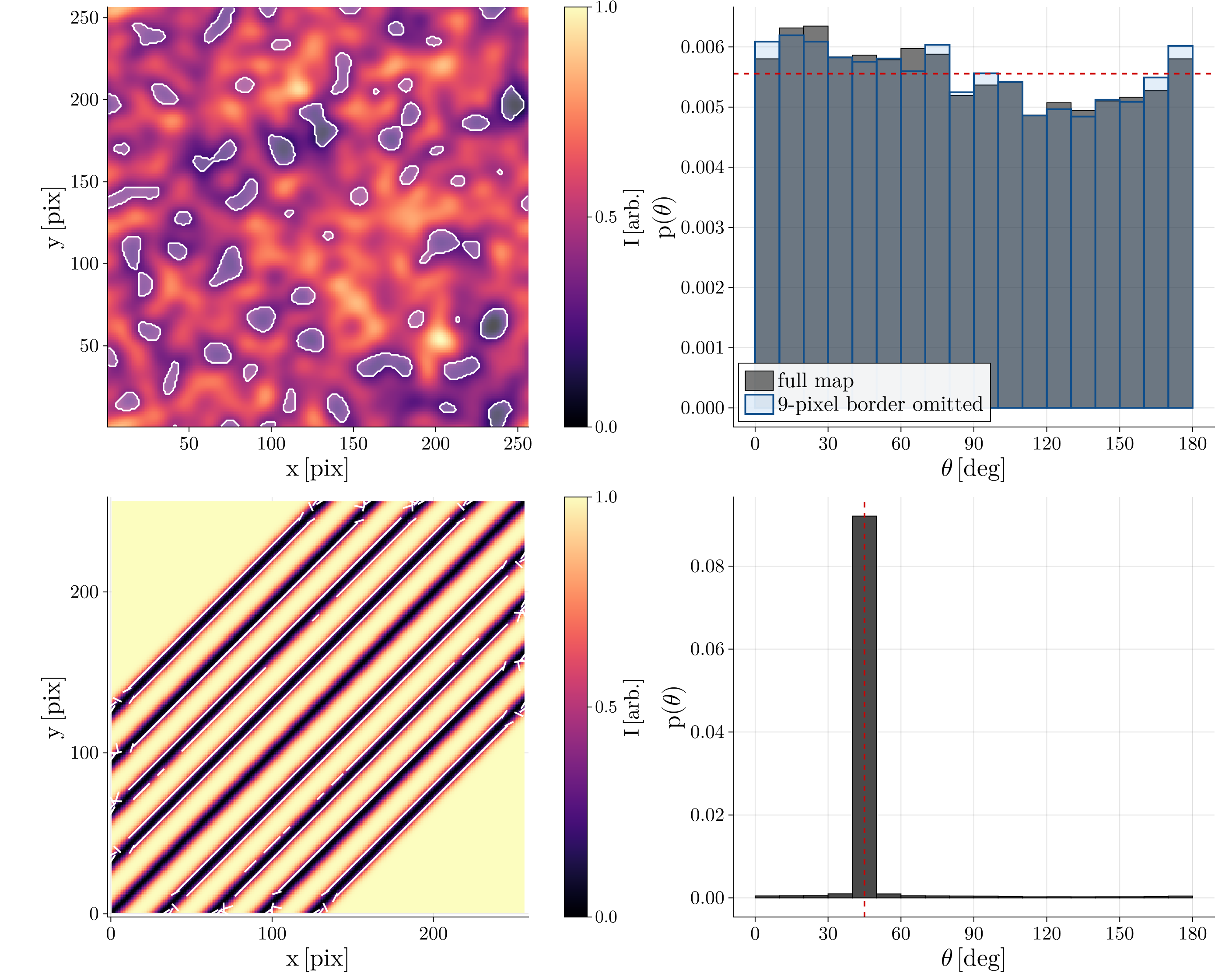}
\caption{
Top row: isotropic random map with the selected low-intensity depolarized zones highlighted, together with the corresponding distribution of tensor-derived orientation angles measured within these zones. The blue outline shows the histogram obtained after excluding a 9-pixel-wide border, corresponding to one tensor-smoothing-kernel width. The dashed red line indicates the uniform distribution expected in the absence of any preferred orientation. The close agreement between the full-map and border-excluded histograms shows that boundary effects have only a minor impact on the recovered angle distribution. Bottom row: synthetic map composed of parallel depolarization bars, with the same low-intensity selection, the extracted short white orientation segments, and the corresponding angle distribution. The dashed red line marks the imposed bar orientation. In both tests, the tensor-based orientation estimator recovers the expected angular distribution, while the remaining bin-to-bin fluctuations do not introduce any significant preferred direction.
}
\label{fig:random_orientation_test}
\end{figure}

Figure~\ref{fig:random_orientation_test} summarizes the two controls. In the isotropic random map, the highlighted low-intensity zones do not organize along a preferred direction, and the recovered angles remain close to a random distribution. The residual bin-to-bin departures from a flat histogram are caused by finite-image edge effects rather than an ordered pattern introduced by the algorithm. In the bar map, the recovered angles cluster around the imposed direction, with the remaining width again dominated by finite-size and boundary effects on bars intersecting the image edges.

\subsection{Alternative smoother filter}\label{Sec: Appendix_filter}
\begin{figure}
    \centering
    \includegraphics[width=\linewidth]{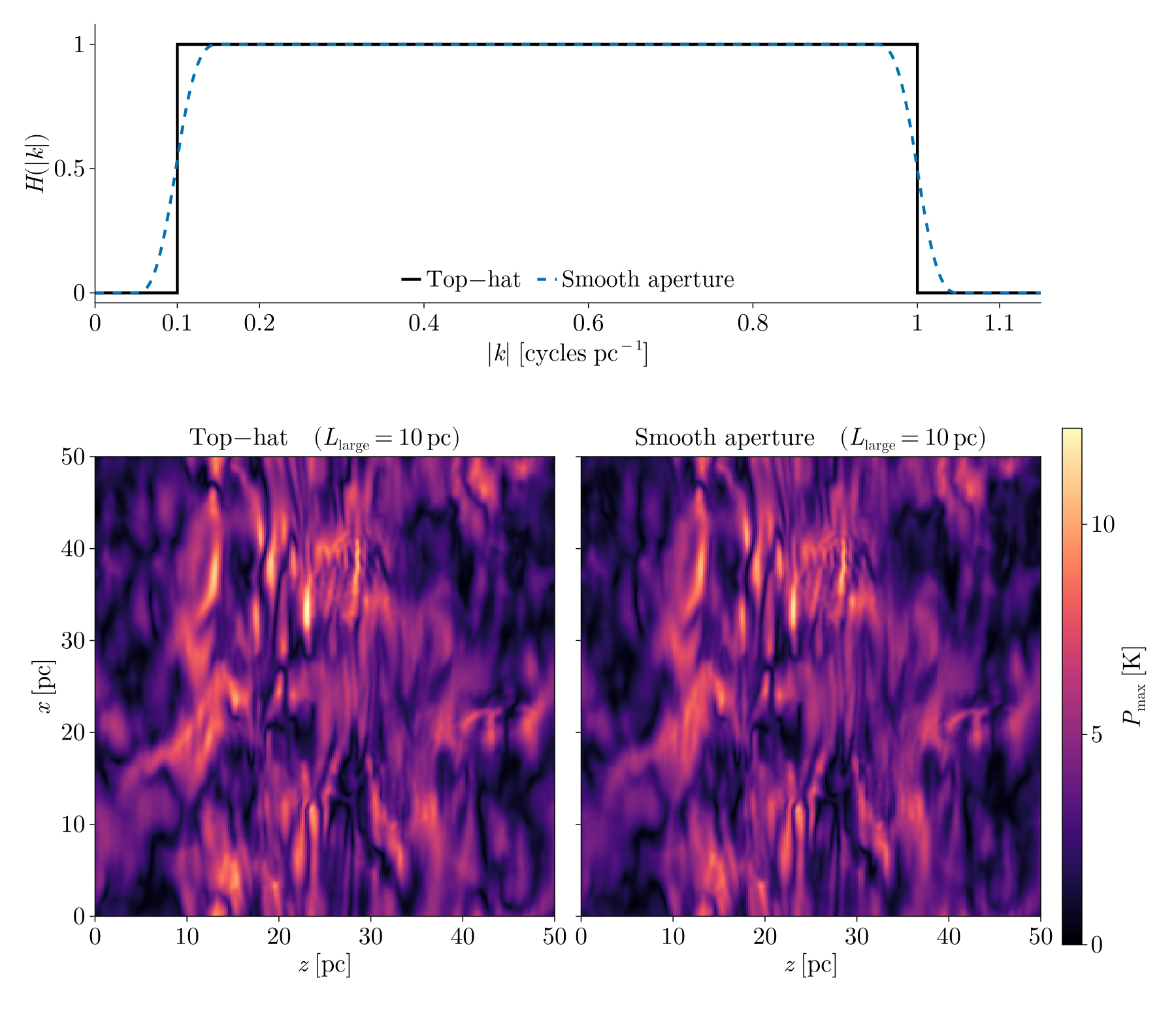}
    \caption{Comparison between a sharp top-hat Fourier filter and a smooth aperture adopted in this work. The top panel shows the corresponding transfer functions $H(|k|)$ as a function of spatial frequency, with the same nominal large-scale cutoff, $L_{\rm large}=10$ pc. The bottom panels show the resulting $P_{\max}$ maps obtained with the top-hat filter (left) and the smooth aperture (right). The smooth transition at the filter boundaries suppresses the abrupt discontinuities of the top-hat window while preserving the same range of spatial scales and the main morphology of the polarized emission.}
    \label{fig:smoothfiltering}
\end{figure}

We also tested whether the sharp Fourier-space truncation introduced by the top-hat filter could affect the morphology of the filtered maps. Figure~\ref{fig:smoothfiltering} compares the top-hat window with a smooth aperture having the same nominal cutoff scale, $L_{\rm large}=10$ pc. The smooth aperture gradually attenuates Fourier modes around the cutoff frequencies, whereas the top-hat filter removes them abruptly. Despite this difference in the transfer function, the resulting $P_{\max}$ maps show very similar large-scale morphology and reproduce the same prominent filamentary and depolarized structures. The smooth aperture mainly reduces the sharpness of the Fourier-space transition and the associated ringing, without significantly changing the structures identified in the map. This indicates that the features discussed in the main analysis are robust against the precise shape of the adopted Fourier filter.
\subsection{Alternative LOS geometry}\label{Sec: Appendix_parallel}

\begin{figure}[!htbp]
\centering
\includegraphics[width=\columnwidth]{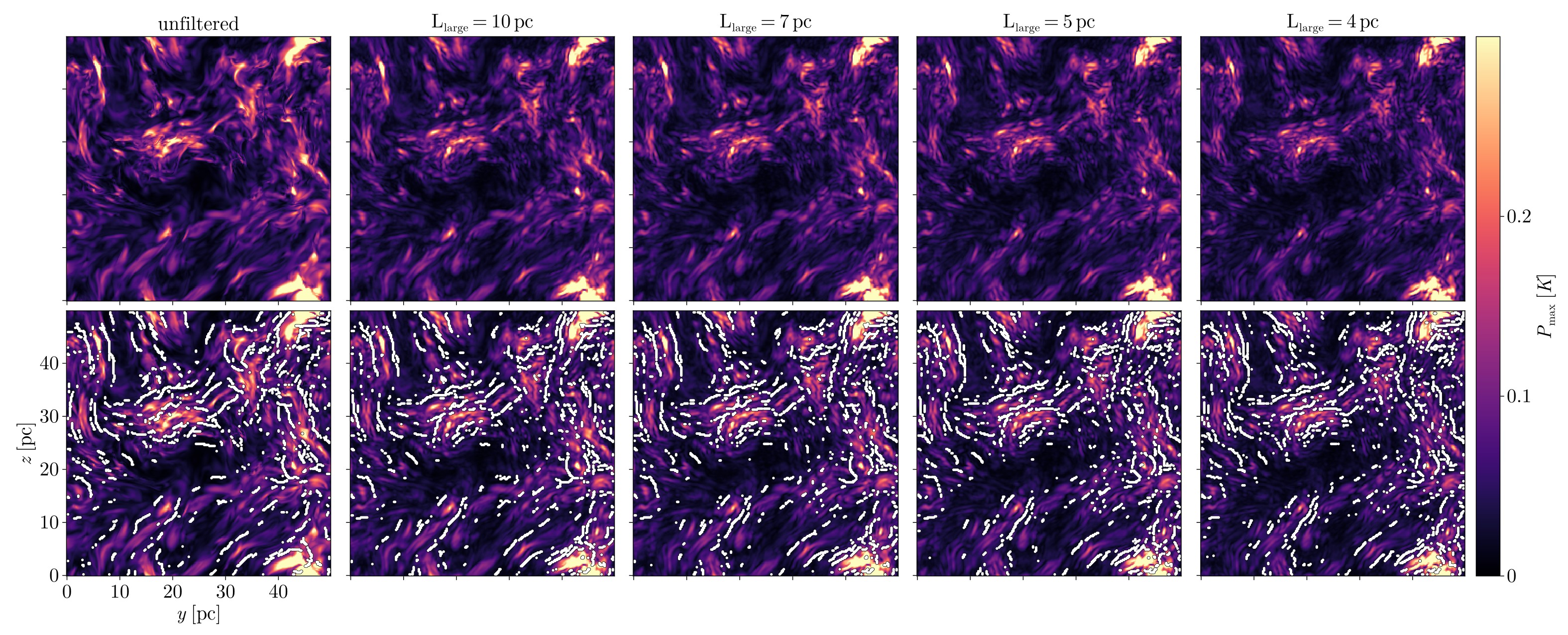}
\caption{$P_{\max}$ maps for a LOS along the $x$-axis, before filtering and after applying spatial filters with $L_{\mathrm{large}}=10,\ 7,\ 5,$ and $4$ pc. The first row shows the maps alone; the second row shows the same maps with the extracted canal centerlines overplotted. All panels use the same color scale.}
\label{fig:pmax_canals_losx}
\end{figure}

For LOS $\parallel \langle \vec{B} \rangle$, the map morphology changes with filtering in the same qualitative way as in the main case (see Fig.~\ref{fig:pmax_canals_losx}): the large-scale background is reduced, the valleys become thinner, and the canal network becomes more fragmented, with a larger number of connected structures. In this geometry, $\vec{B}_\perp$ is weaker because the ordered field lies mostly along the LOS. We therefore retain only the compact zone-count diagnostic.

\begin{figure}[!htbp]
\centering
\includegraphics[width=\columnwidth]{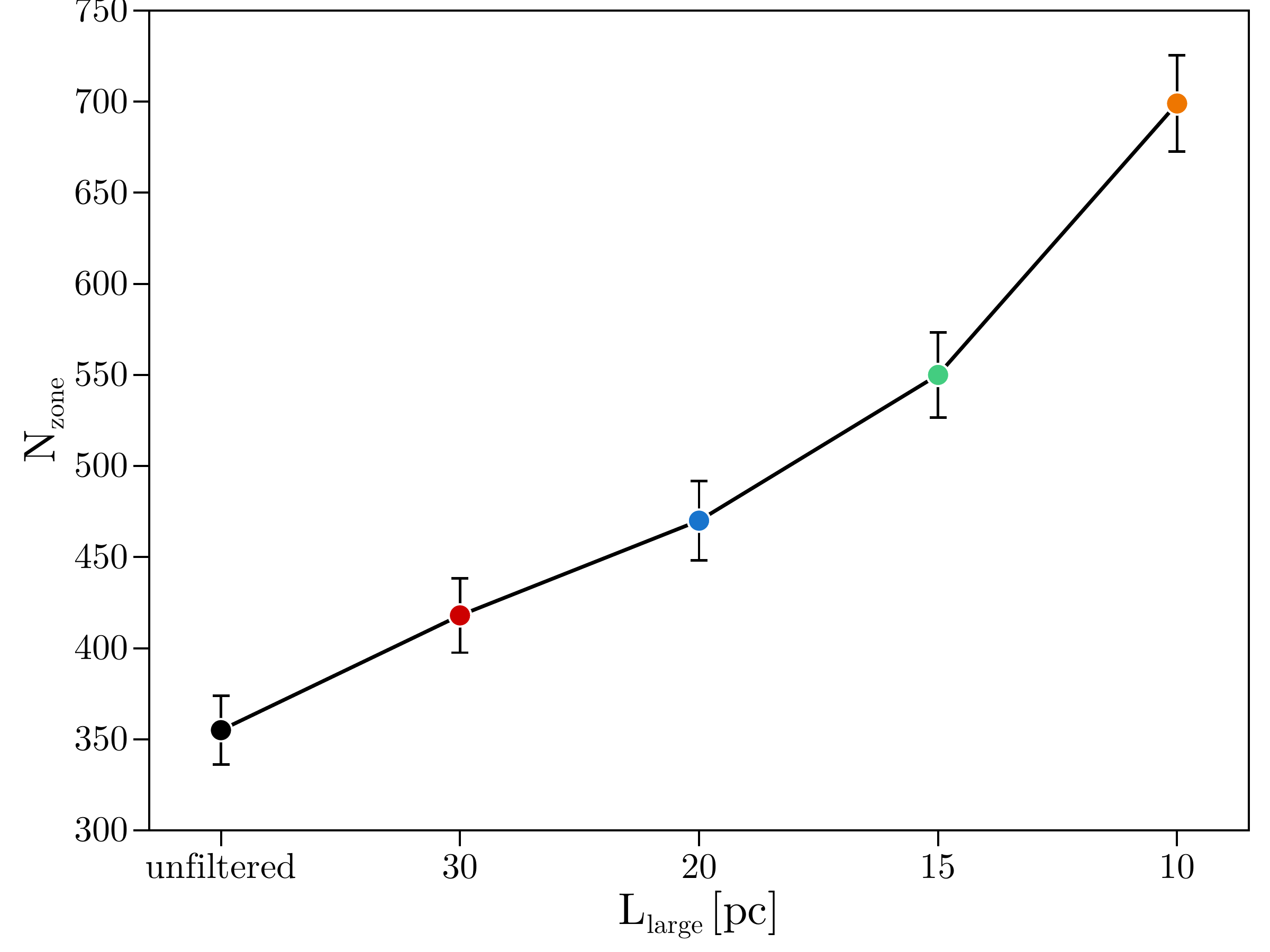}
\caption[Number of depolarized zones for LOS $\parallel \langle \vec{B} \rangle$]{Number of connected depolarized zones, $N_{\mathrm{zone}}$, measured on the thresholded $D_{\rm s}$ map for LOS $\parallel \langle \vec{B} \rangle$. As in the main text, the same zone definition is used in all maps.}
\label{fig:zonecount_losx}
\end{figure}

The raw zone count is already high in the unfiltered map, with 355 connected regions, and increases to 418, 470, 550, and 699 after filtering. The fragmentation observed for LOS $\perp \langle \vec{B} \rangle$ is therefore also present in this geometry, although it remains less pronounced when $\vec{B}_\perp$ is weaker.

\subsection{Test on a second MHD cube}
\label{Sec: Appendix_morecube}

To assess whether the main trends depend on a specific realization, we repeated a compact version of the filtered-$P_{\max}$ analysis on a second cube from the same \texttt{RAMSES} suite, again with LOS $\perp \langle \vec{B} \rangle$. We retained the same transfer function, RM-synthesis reconstruction, and local-deficit map definition as in the main text, while restricting the analysis to the principal morphological diagnostics.

\begin{figure*}[!t]
\centering
\includegraphics[width=\textwidth]{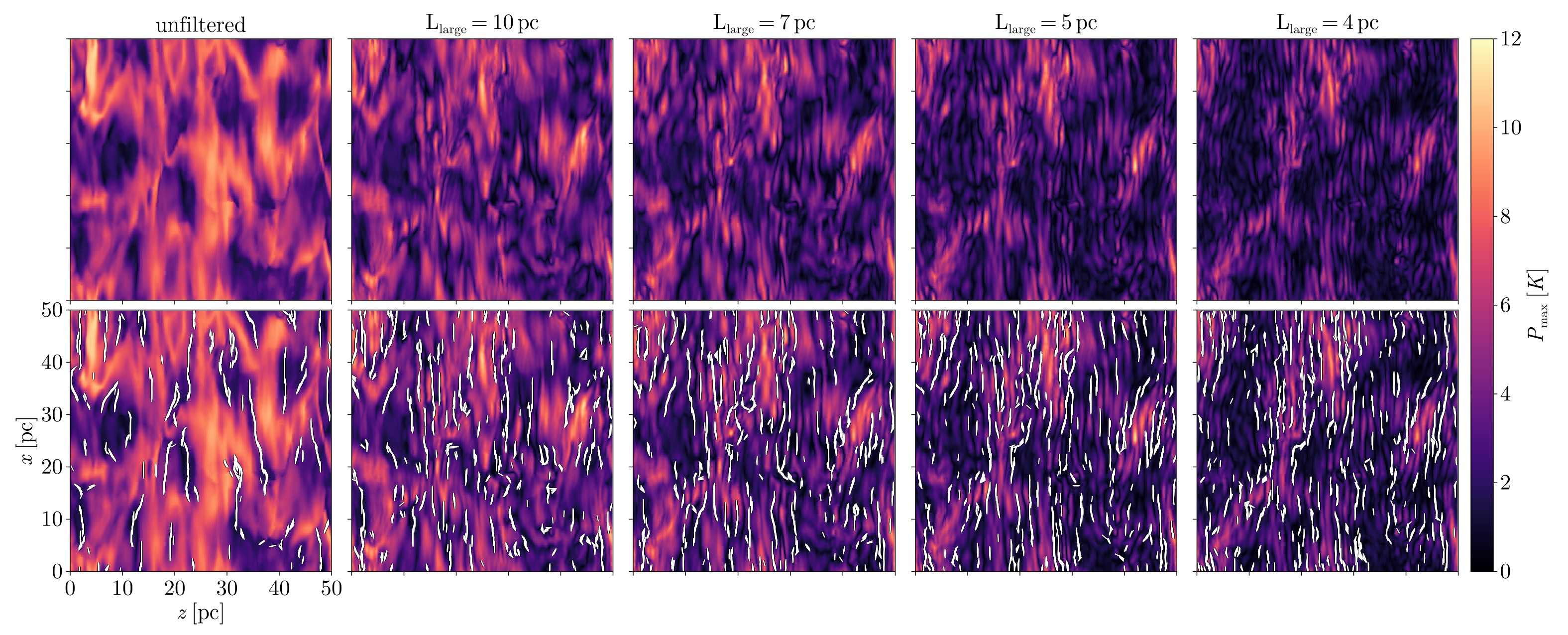}
\caption[$P_{\max}$ maps for a second cube]{Filtered $P_{\max}$ maps for a second cube from the same simulation suite, shown before filtering and after the same four spatial filters considered for LOS $\perp \langle \vec{B} \rangle$. As in the main text, the top row shows the maps alone, and the bottom row shows the extracted canal centerlines.}
\label{fig:secondcube_pmax}
\end{figure*}

Figure~\ref{fig:secondcube_pmax} shows the same progression as in the reference case. The unfiltered map is dominated by broader depolarized regions. After filtering, these regions split into a denser set of thinner valleys while the preferred projected direction remains visible.

\begin{figure}[!htbp]
\centering
\includegraphics[width=\columnwidth]{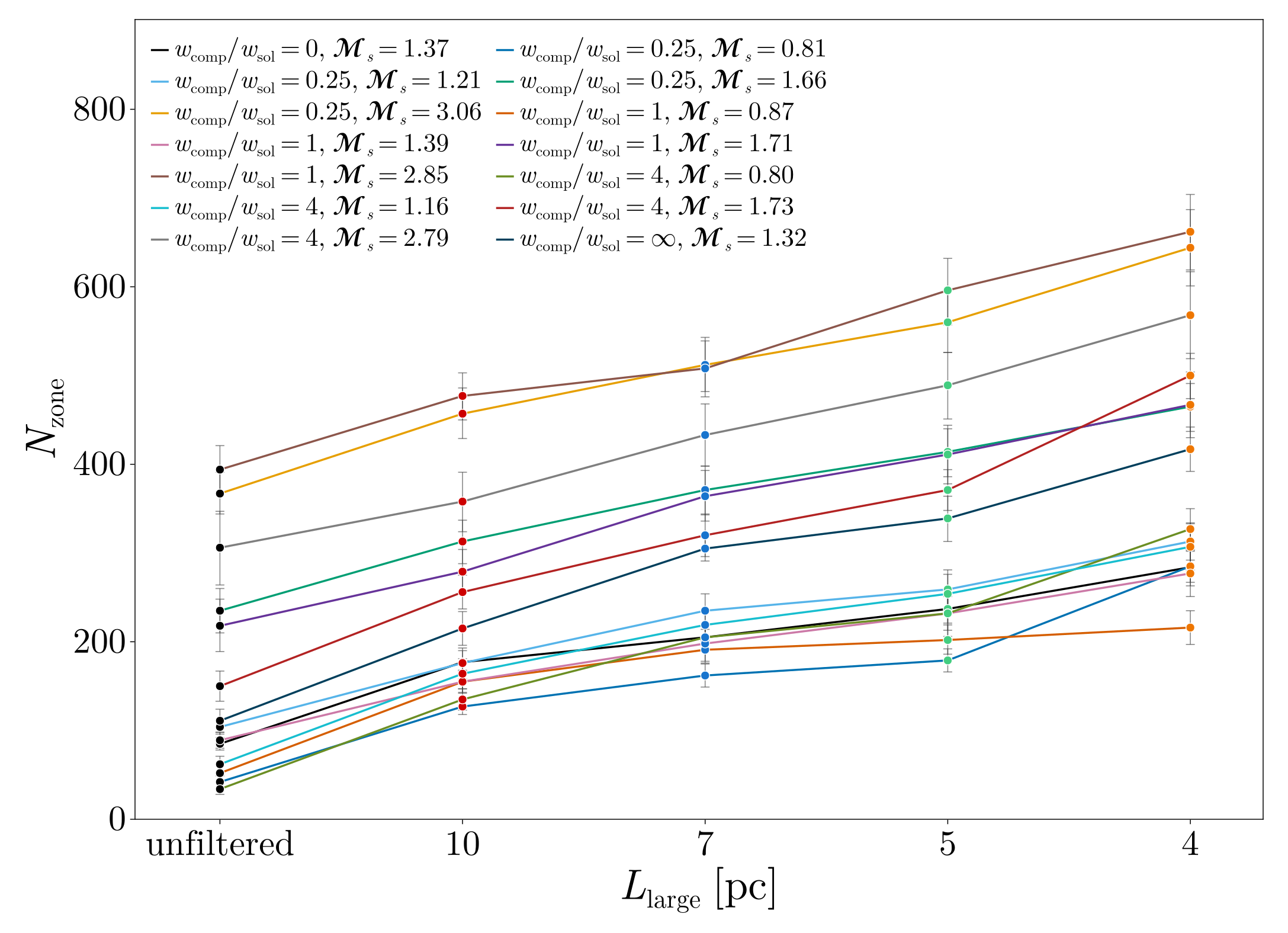}
\caption{Number of connected depolarized zones, $N_{\mathrm{zone}}$, measured on the thresholded $D_{\rm s}$ map for the full suite of MHD cubes, before the minimum-area cut. Results are shown without filtering and for $L_{\rm large}=10$, 7, 5, and 4 pc, with a fixed smallest retained scale of 1 pc. Points show the counts for the 90th-percentile threshold and a smoothing diameter of 19 pixels. Error bars span the 16th–84th percentiles of 4000 spatial block
bootstrap replicates. The legend gives the compressive-to-solenoidal forcing-weight ratio, \(w_{\rm comp}/w_{\rm sol}\), and the one-dimensional sonic Mach number.}
\label{fig:secondcube_zonecount}
\end{figure}

Figure~\ref{fig:secondcube_zonecount} confirms that the fragmentation trend is not restricted to the reference cube. The exact counts vary between realizations, but the same transfer function again breaks broader valleys into more connected depolarization structures. The compact zone-count diagnostic confirms this trend: the raw number of connected depolarized zones rises from 85 without filtering to 177, 205, 237, and 284 for $L_{\rm large}=10$, 7, 5, and 4 pc, respectively, for the second cube presented in Figure~\ref{fig:secondcube_pmax}. Figure~\ref{fig:secondcube_zonecount} shows the same trend across all MHD simulations in the suite with respect to filtering. The apparent increase in the number of depolarization canals with sonic Mach number may reflect the growing importance of compressive structures and shocks in more supersonic turbulence. Shocks have previously been proposed as a possible origin of depolarization canals because they can generate sharp Faraday-depth discontinuities \citep{Fletcher2006, Fletcher2007}. Testing this connection directly would require identifying shocks in the simulations and comparing their locations with the extracted canals.

\subsection{Synchrotron canal extraction without Faraday rotation}\label{Sec: Appendix_noFaraday}

To isolate the role of Faraday rotation, we repeated the filtering and canal-extraction procedure on synchrotron cubes generated by a separate \texttt{MOOSE} run with the LOS Faraday term disabled, using the same simulation and LOS $\perp \langle \vec{B} \rangle$ as in the main text. The intrinsic emissivity was retained, while the LOS Faraday term was set to zero. Starting from the corresponding $Q_\nu$ and $U_\nu$ cubes, we applied the same two-dimensional instrumental filter and recomputed $P_{\max}$ using the same RM-synthesis step. Depolarized zones and canal lines were then measured with the same $D$, $D_{\rm s}$, and local-structure-tensor definitions as in Sect.~\ref{Sec: Canal definition}.

\begin{figure*}[!t]
\centering
\includegraphics[width=\textwidth]{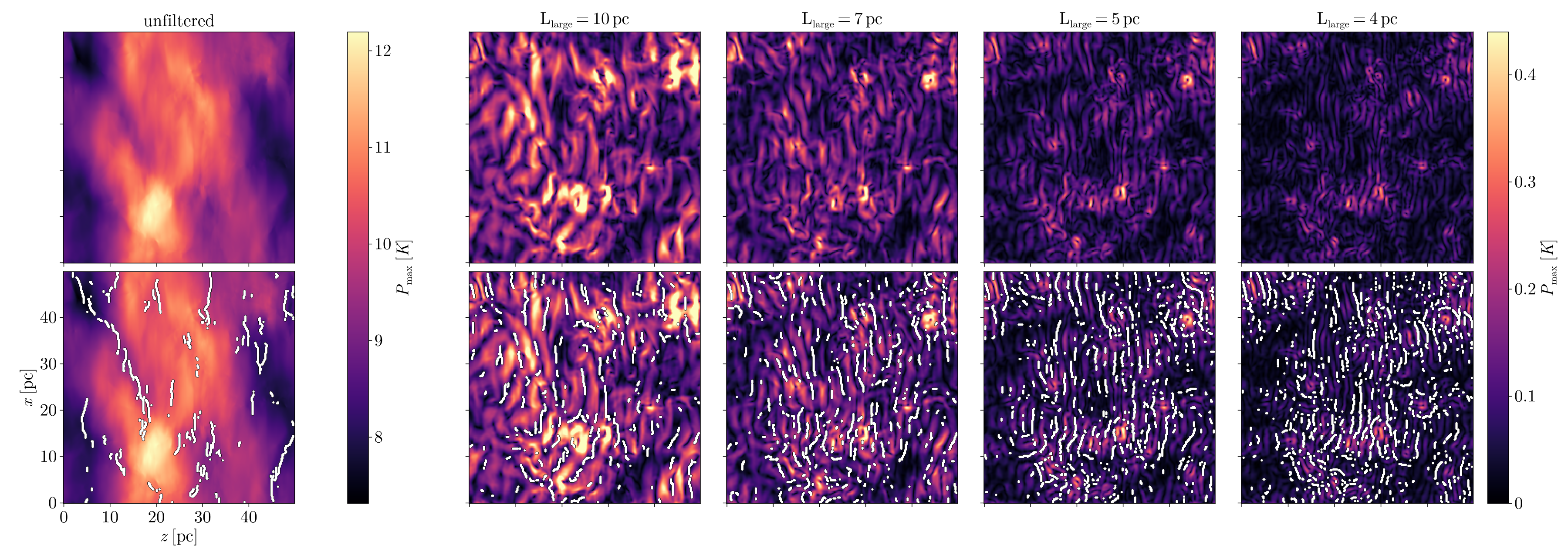}
\caption[$P_{\max}$ maps without Faraday rotation]{$P_{\max}$ maps recomputed from the $Q_\nu$ and $U_\nu$ cubes without Faraday rotation, before filtering and after the four selected instrumental filters. The unfiltered map uses its own color scale, while the four filtered maps share a second color scale so that their amplitudes can be compared directly.}
\label{fig:nofaraday_maps}
\end{figure*}

Figure~\ref{fig:nofaraday_maps} isolates the action of the spatial filter on the maps. The unfiltered map contains broad, smooth minima, whereas filtering breaks these minima into narrower valleys and a denser canal network, even though the input cubes contain no Faraday rotation. The filtering step therefore produces canal-like fragmentation even in the absence of Faraday rotation.

This behavior is also consistent with the strong morphological similarity between the no-Faraday $P_{\max}$ map and the synchrotron Stokes $I$ map, as confirmed by their high point-to-point Pearson correlation coefficient, $r = 0.9914$. Without Faraday rotation, the complex polarization reduces to the LOS integral of the intrinsic polarized emissivity,
\begin{equation}
P_\nu(x,y)=\int \epsilon_{\rm pol}(x,y,s,\nu)\,e^{2i\psi_{\rm src}(x,y,s)}\,ds,
\end{equation}
with no additional phase factor proportional to $\phi\,\lambda^2$. For the present LOS $\perp\langle\vec{B}\rangle$, the projected field maintains one dominant orientation, so the intrinsic angle $\psi_{\rm src}$ varies only moderately along the LOS. In that limit, the phase factor remains sufficiently coherent that
\begin{equation}
P_\nu(x,y)\simeq e^{2i\psi_0(x,y)}\int \epsilon_{\rm pol}(x,y,s,\nu)\,ds,
\end{equation}
and the polarized amplitude becomes
\begin{equation}
|P_\nu(x,y)|\simeq \int \epsilon_{\rm pol}(x,y,s,\nu)\,ds.
\end{equation}
The RM-synthesis signal is then concentrated near $\phi=0$, so $P_{\max}$ no longer probes a substantially different quantity and mainly traces the integrated intrinsic polarized emissivity. Since the synchrotron total intensity obeys
\begin{equation}
I_\nu(x,y)\propto \int \epsilon_I(x,y,s,\nu)\,ds,
\end{equation}
the two maps are expected to resemble each other whenever the intrinsic polarization fraction and projected-field angle remain sufficiently ordered along the LOS. In this no-Faraday control, the spatial filter therefore acts primarily on an amplitude map that is already close to the intrinsic synchrotron structure.

\begin{figure}[!htbp]
\centering
\includegraphics[width=\columnwidth]{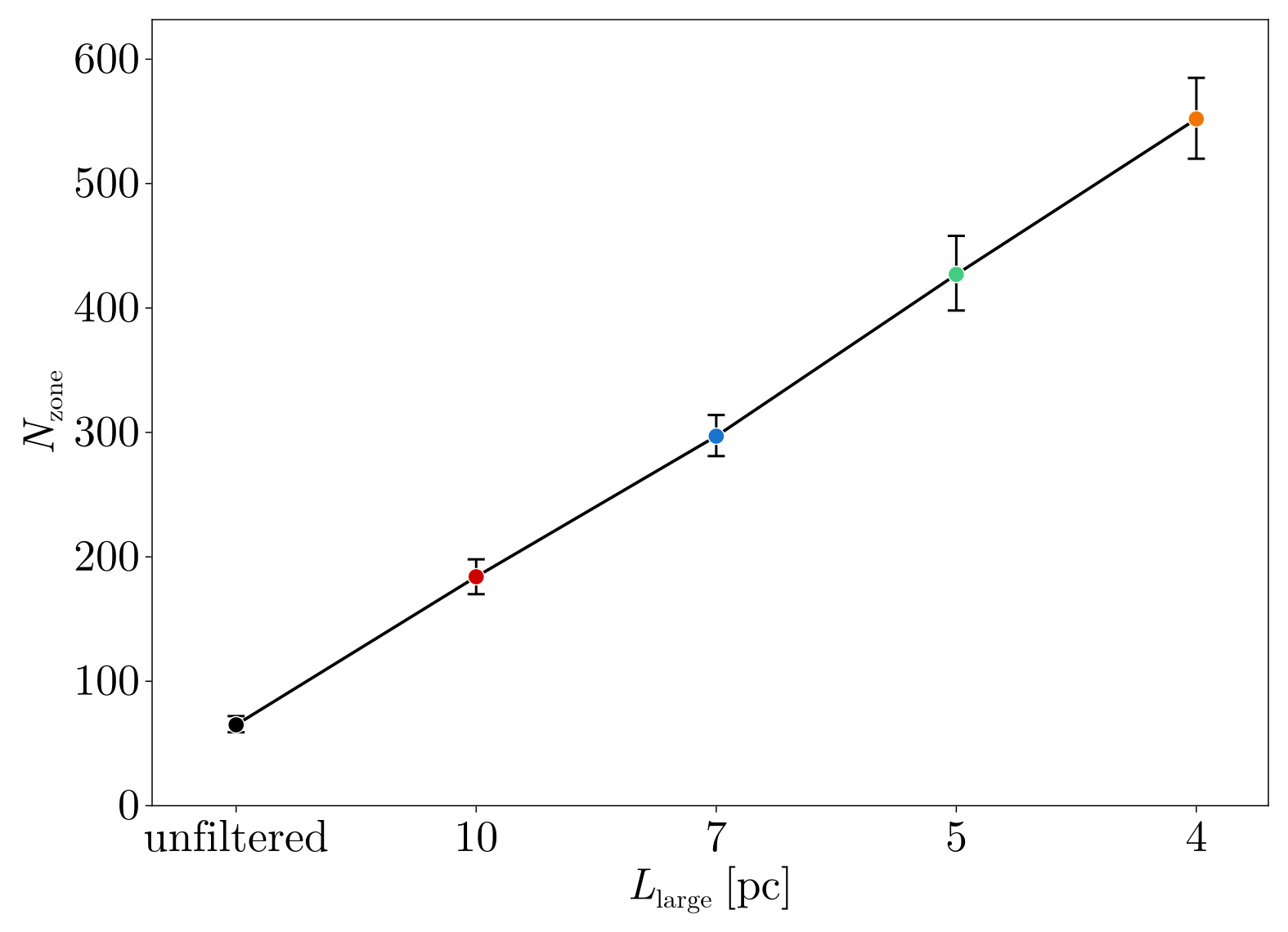}
\caption{Number of connected depolarized zones, $N_{\mathrm{zone}}$, identified in the thresholded $D_s$ maps derived from $P_{\max}$ without Faraday rotation, before filtering and for $L_{\mathrm{large}}=10,\,7,\,5,$ and $4\,\mathrm{pc}$. The same extraction parameters are used for all maps. Error bars span the 16th--84th percentiles of 4000 spatial block bootstrap realizations, using blocks of $12.5\,\mathrm{pc}$ per side. Complete zones are assigned to blocks by their centroids. These intervals quantify spatial sampling variability within the simulated maps at fixed extraction parameters.}
\label{fig:zonecount_nofaraday}
\end{figure}

Figure~\ref{fig:zonecount_nofaraday} quantifies this fragmentation in the absence of Faraday rotation. The raw zone count rises from 65 without filtering to 184, 297, 427, and 552 for $L_{\rm large}=10$, 7, 5, and 4 pc, respectively. For regions containing at least 12 pixels, the median area decreases from 118.5 pixels in the unfiltered map to 37.5, 27, 22.5, and 22.5 pixels along the same sequence. Spatial filtering alone therefore fragments broad depolarized regions into a larger number of smaller connected structures. Faraday rotation is not required for this specific instrumental effect.

\subsection{Dust Stokes maps at 353 GHz under the same spatial filter}
\label{Sec: Appendix_dust353}

To determine whether the morphological response identified for synchrotron polarization is specific to Faraday-affected emission or reflects a more general consequence of spatial filtering, we computed dust Stokes $I$, $Q$, and $U$ at 353 GHz from the same MHD cube and applied the identical transfer function. We used the gas-density cube explicitly as the LOS weight. This same-cube comparison keeps the observing geometry and transfer function fixed while changing the polarized-emission model. We chose 353 GHz, following the standard dust-polarization reference band used in Planck analyses \citep[e.g.,][]{PlanckXXXII, Regaldo2020}.

We adopted $\nu=353$ GHz, $T=18$ K, $\sigma_{353}=1.2\times 10^{-26}\ {\rm cm}^2$, and $p_0=0.2$. We combined the corresponding dust-emissivity constants and the LOS pixel size into a single prefactor $A_{353}$, so that the final maps are reported directly in kelvin. We denoted the two magnetic-field components in the sky plane for the selected LOS by $B_1$ and $B_2$. For each cell, we then defined the total magnetic-field strength
\begin{equation}
B_{\rm tot} = \sqrt{B_1^2 + B_2^2 + B_{\parallel}^2},
\end{equation}
and the inclination and polarization angles are
\begin{equation}
\begin{aligned}
\gamma &= \arcsin\!\left(\frac{B_{\parallel}}{B_{\rm tot}}\right),\\
\psi_B &= \arctan(B_2,B_1) + \frac{\pi}{2}.
\end{aligned}
\end{equation}
The dust Stokes maps were then obtained from the density cube $n(x,y,s)$ by summing along the LOS,
\begin{equation}
\begin{split}
I_{353}(x,y) ={}& A_{353}
\sum_s \left[1-p_0\left(\cos^2\gamma-\frac{2}{3}\right)\right]
n(x,y,s),
\end{split}
\end{equation}
\begin{equation}
\begin{split}
Q_{353}(x,y) ={}& p_0\,A_{353}
\sum_s \left[\cos\!\left(2\psi_B (x,y,s)\right)
\cos^2\!\gamma(x,y,s)\right]
n(x,y,s),
\end{split}
\end{equation}
\begin{equation}
\begin{split}
U_{353}(x,y) ={}& p_0\,A_{353}
\sum_s \left[\sin\!\left(2\psi_B(x,y,s)\right)
\cos^2\!\gamma(x,y,s)\right]
n(x,y,s).
\end{split}
\end{equation}
For this dust control, the final polarized-amplitude map is defined as
\begin{equation}
P_{353}=\sqrt{Q_{353}^2+U_{353}^2}.
\end{equation}

\begin{figure*}[!t]
\centering
\includegraphics[width=\textwidth]{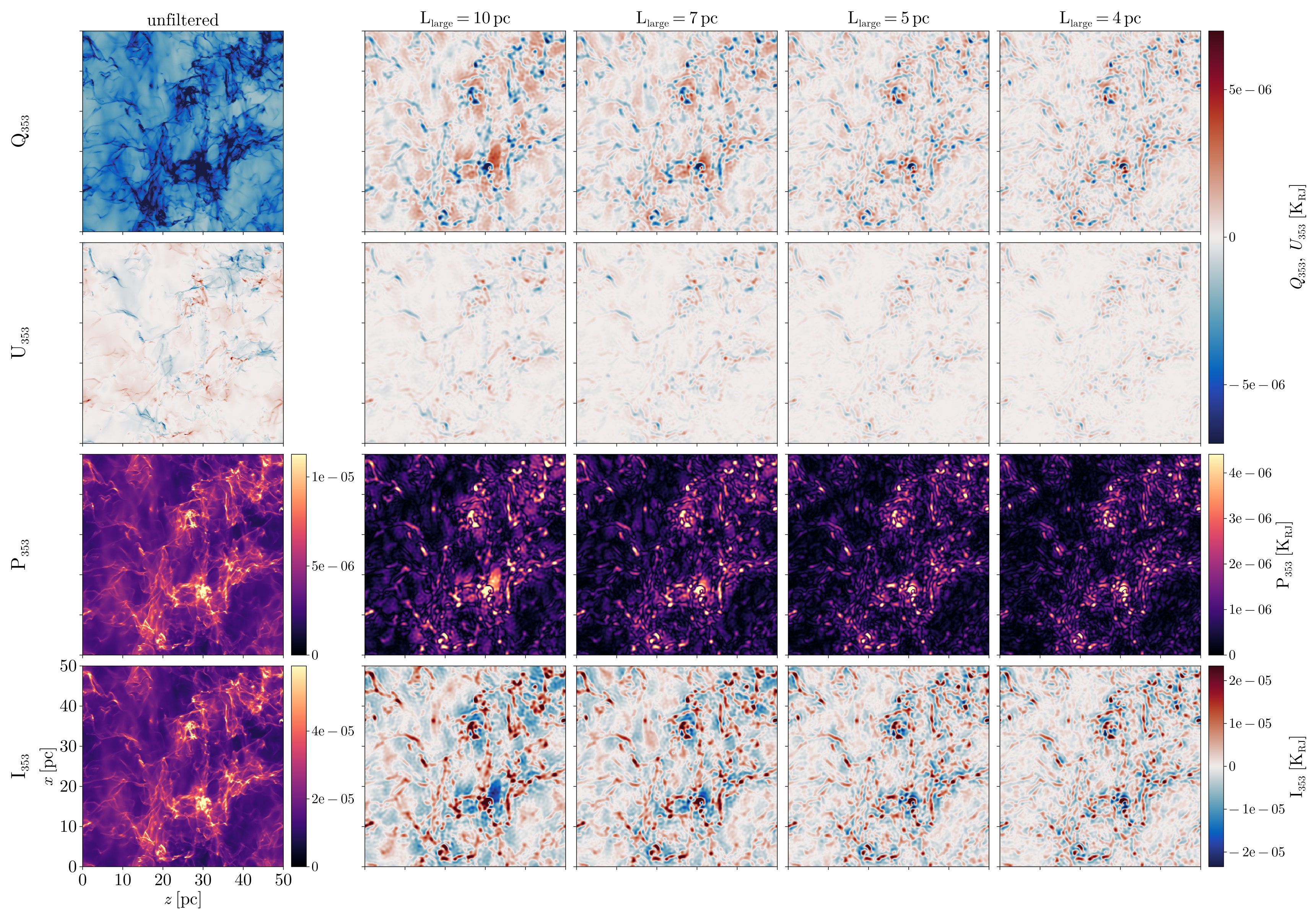}
\caption[Dust Stokes maps at 353 GHz under the same spatial filter]{Dust Stokes $Q_{353}$, $U_{353}$, $I_{353}$, and $P_{353}$ maps, expressed in kelvin, built from the same simulation cube and for the same LOS as in the main text, in the unfiltered case and after the four selected spatial filters. The first column shows the unfiltered maps, and the next columns show the filtered maps for $L_{\rm large}=10$, 7, 5, and 4 pc. The unfiltered dust Stokes $I$ and $P_{353}$ panels use their own color scales, while the filtered panels share separate common scales across the four selected filters.}
\label{fig:dust353_maps}
\end{figure*}

Figure~\ref{fig:dust353_maps} provides the dust counterpart of the synchrotron Stokes-map comparison. The same filter removes the smooth large-scale component of the dust Stokes $I$ emission, leaving a residual pattern of finer fluctuations. The dust $Q$ and $U$ maps, which already contain sign changes associated with the projected-field geometry, are likewise sharpened by the filtering step. The additional $P_{353}$ row shows how the same sequence reshapes the final dust-polarized amplitude from the unfiltered map to the four spatial filters considered. By keeping the simulation cube and transfer function fixed, this comparison separates the generic consequences of spatial filtering from those that depend on the observable itself.

\section{Inertia matrix of the depolarized zones}
\label{Sec: Appendix_inertia}

The morphology of each connected depolarized region $\mathcal{R}$ was characterized using the two-dimensional inertia-matrix formalism described in Sect.~2 of \citet{Hennebelle2013}. For a region of area $A$ and center of mass $(\bar{x},\bar{y})$, we defined
\begin{equation}
\mathbf{M} = \frac{1}{A}\sum_{(x,y)\in\mathcal{R}}
\begin{pmatrix}
(x-\bar{x})^2 & (x-\bar{x})(y-\bar{y}) \\
(x-\bar{x})(y-\bar{y}) & (y-\bar{y})^2
\end{pmatrix}.
\end{equation}
We denoted by $\lambda_{\min}\le \lambda_{\max}$ the two eigenvalues of $\mathbf{M}$ and defined the two characteristic sizes as
\begin{equation}
\mu_{\min}=\sqrt{\lambda_{\min}},
\qquad
\mu_{\max}=\sqrt{\lambda_{\max}}.
\end{equation}
We then defined the aspect ratio directly from the inertia matrix as
\begin{equation}
\frac{\mu_{\min}}{\mu_{\max}} = \sqrt{\frac{\lambda_{\min}}{\lambda_{\max}}}.
\end{equation}
This ratio approaches 1 for round regions and becomes small for filamentary ones. The eigenvector associated with $\lambda_{\max}$ gives the main axis of the region.

\section{Detailed derivation of the power transfer}
\label{Sec: Appendix_power_transfer}

This appendix derives the spectral transfer produced when one filtered Stokes parameter is squared and explains why the polarized intensity $P=\sqrt{Q^2+U^2}$ behaves differently.

We consider one real field $X(x)$, which can represent either Stokes $Q$ or Stokes $U$. After filtering by the instrumental transfer function $H(k)$,
\begin{equation}
\widehat{X_{\rm f}}(k)=H(k)\,\widehat{X}(k),
\end{equation}
so that in real space
\begin{equation}
X_{\rm f}(x)=\int \widehat{X}(k)\,H(k)\,e^{2\pi i kx}\,dk.
\end{equation}
The squared field is a product in real space,
\begin{equation}
X_{\rm f}^2(x)=X_{\rm f}(x)\,X_{\rm f}(x),
\end{equation}
which becomes a self-convolution in Fourier space:
\begin{equation}
\widehat{X_{\rm f}^2}(k)=
\int \widehat{X_{\rm f}}(q)\,\widehat{X_{\rm f}}(k-q)\,dq
=
\int \widehat{X}(q)\,\widehat{X}(k-q)\,H(q)\,H(k-q)\,dq.
\label{eq:appendix_x2conv}
\end{equation}
The power spectrum of the squared field is then
\begin{equation}
S_{X^2}(k)=\left|\widehat{X_{\rm f}^2}(k)\right|^2 .
\end{equation}

If the transmitted band is narrow around $k_0>0$, the filtered real field can be written as
\begin{equation}
X_{\rm f}(x)=\frac{1}{2}\left[A(x)e^{i2\pi k_0x}+A^\ast(x)e^{-i2\pi k_0x}\right],
\label{eq:appendix_envelope}
\end{equation}
where $A(x)$ is a slowly varying complex envelope. Squaring Eq.~(\ref{eq:appendix_envelope}) gives

\begin{equation}
X_f^2(x) = \frac{1}{2}|A(x)|^2 + \frac{1}{4}A^2(x)e^{4\pi i k_0 x} + \frac{1}{4}A^{*2}(x)e^{-4\pi i k_0 x}.
\label{eq:appendix_envelope_square}
\end{equation}
Equation~(\ref{eq:appendix_envelope_square}) shows that the low-$k$ term arises from the envelope power $|A|^2$, whereas the shifted lobes around $\pm 2k_0$ arise from the carrier $e^{\pm 4\pi i k_0x}$ multiplied by the squared envelope. The factor of two therefore does not rely on a single pure cosine, but applies to any narrow-band real field with a slowly varying envelope.

The single-mode limit is recovered by taking $A(x)=A_0e^{i\varphi}$ constant:
\begin{equation}
X_f(x) = A_0\cos(2\pi k_0x+\phi), \quad X_f^2(x) = \frac{A_0^2}{2} \left[1+\cos(4\pi k_0x+2\phi)\right].
\end{equation}
In the numerical spectra, the peak of $S_{X^2}$ need not lie exactly at $2k_0$. The transmitted band has a finite width, the intrinsic spectrum is not flat within that band, and the low-$k$ contribution can remain strong. The same derivation applies separately to $Q$ and $U$. If either component is filtered into a narrow band around $\pm k_0$, then $Q_{\rm f}^2$ and $U_{\rm f}^2$ inherit the same self-convolution rule and may both develop power near $\pm 2k_0$.

The instrumental filter removes low-wavenumber modes from $Q$ and $U$, but the relevant observable is the modulus of the filtered complex polarization. Defining
\begin{equation}
\mathcal{P}_{\rm f}(x)=Q_{\rm f}(x)+i\,U_{\rm f}(x),
\end{equation}
the polarized intensity is
\begin{equation}
P(x)=\sqrt{Q_{\rm f}^2(x)+U_{\rm f}^2(x)} = |\mathcal P_{\rm f}(x)|,
\end{equation}
and is therefore a nonlinear observable that measures the amplitude of the filtered complex polarization.

If the filtered field is dominated by modes in a narrow band around $k_0$, it can be written as
\begin{equation}
\mathcal P_{\rm f}(x) \simeq A(x)e^{2\pi ik_0 x},
\end{equation}
where $A(x)$ is a slowly varying envelope. The modulus then gives
\begin{equation}
P(x) = |A(x)|.
\end{equation}
The fast oscillatory factor cancels exactly, so the spatial variations of $P$ are controlled by the envelope $A(x)$, which varies on scales much larger than $1/k_0$.

More generally, for a superposition of nearby modes, the amplitude $P(x)$ is governed by interference between modes with wavenumbers $k_i \approx k_j$, producing modulations at wavenumbers of order $|k_i-k_j| \ll k_0$. As a result, $P$ contains power at low $k$, even though such modes are absent from the filtered Stokes fields $Q_{\rm f}$ and $U_{\rm f}$.
\end{document}